\documentclass[aps,prd,11pt,amsmath,floats,floatfix, twocolumn,superscriptaddress,nofootinbib,showpacs, reprint,longbibliography]{revtex4-2}
\usepackage{graphicx} 
\usepackage{mathrsfs}
\usepackage{amsmath, amssymb, graphicx}
\usepackage[pagebackref=false, colorlinks=true]{hyperref}
\hypersetup{colorlinks,linkcolor=blue,urlcolor=blue}

\usepackage{amsthm}
\usepackage{setspace}

\usepackage{braket}
\usepackage{mathrsfs}
\usepackage[dvipsnames]{xcolor}
\usepackage[utf8]{inputenc}
\usepackage[english]{babel}
\usepackage{bm}

\makeatletter
\def\frontmatter@preabstractspace{\baselineskip}
\makeatother

\begin{document}

\title{Particle creation in self-similar charged Vaidya spacetime}
\author{Ritwika Ghoshal}
\email{ritwikaghoshal1997@gmail.com}
\affiliation{Department of Physics, Indian Institute of Technology Kanpur, Kalyanpur, Kanpur, Uttar Pradesh 208016, India.}

\author{Sabyasachi Maulik}
\email{sabyasachi.maulik@sxuk.edu.in}
\affiliation{Xavier School of Engineering and Technology, St. Xavier's University, Kolkata, Action Area III B, Newtown, Kolkata, West Bengal 700160, India.}

\author{Nilay Kundu}
\email{nilayhep@iitk.ac.in}
\affiliation{Department of Physics, Indian Institute of Technology Kanpur, Kalyanpur, Kanpur, Uttar Pradesh 208016, India.}

\author{Srijit Bhattacharjee}
\email{srijuster@gmail.com}
\affiliation{Indian Institute of Information Technology Allahabad (IIITA), Devghat, Jhalwa, Prayagraj, Uttar Pradesh 211015, India.}

\begin{abstract}
   We study massless scalar particle creation in a self-similar Reissner–Nordström–Vaidya (RNV) spacetime comprised of shell-focusing singularities. 
   The homothetic Killing symmetry of RNV metric is used to separate the massless scalar wave equation, and the spectrum of created particles is obtained using Bogoliubov transformations. A quasithermal spectrum with a frequency-dependent effective temperature is found. In the absence of scattering by the singularity, a thermal spectrum is recovered, with a temperature different from the Hawking temperature of the final black hole. The modified temperature is related to the geometric surface gravity of the homothetic Killing horizon and its increase is consistent with the positivity of the energy flux carried by the infalling matter. We show that this structure is in fact universal, extending the analysis to the class of self-similar Husain--Vaidya spacetimes, and further to arbitrary self-similar spherically symmetric collapse. We show for all the cases the emitted temperature exceeds that of the final black hole precisely when the infalling energy flux is positive.
\end{abstract}

\maketitle


\newpage

\section{Introduction} \label{sec:intro}

The study of quantum fields in curved spacetime provides a natural setting for understanding the interplay between gravitation and quantum theory \cite{Birrell:1982ix}. One of its most remarkable predictions is Hawking radiation, in which black holes emit quantum particles with a thermal spectrum as a consequence of quantum fields propagating in a gravitational background \cite{Hawking:1975vcx, Wald:1975kc}. This phenomenon establishes a connection between gravity, quantum theory, and thermodynamics, and suggests that the geometrical properties of a black hole are intimately related to its quantum behavior \cite{Bardeen:1973gs, Bekenstein:1973ur}. While Hawking's original derivation concerns the late-time radiation from a black hole formed through gravitational collapse, particle creation in more general time-dependent geometries has also been extensively studied \cite{Parker:1968mv, Parker:1971pt, Ford:2021syk}.

In the semiclassical approximation, quantum fields propagate on a classical spacetime background. One can then study particle creation during gravitational collapse by tracing the field modes between the asymptotic past and future. The formation of spacetime singularities during gravitational collapse raises an important question about the limits of classical general relativity: can a singularity that is visible to distant observers persist once quantum effects are taken into account? The weak cosmic censorship conjecture suggests that singularities formed from generic, physically admissible initial data should be hidden from distant observers behind event horizons \cite{Penrose:1969pc, Wald:1997wa}. Yet several models of gravitational collapse admit solutions in which locally or globally naked singularities may form from regular initial data \cite{Christodoulou:1984mz, Joshi:1993zg, Christodoulou:1994hg, Harada:2001nj, doi:10.1142/S0217751X18501026}. These spacetimes allow one to study the behavior of quantum fields in the vicinity of regions of arbitrarily large curvature. In particular, particle creation and the associated stress-energy flux may become significant near a Cauchy horizon, raising the possibility that quantum backreaction could alter the classical evolution. In order to address this possibility, one needs to specify a quantum state on a regular initial hypersurface and study the propagation of fields through the collapsing geometry.

An early investigation of particle creation during the formation of naked singularities was carried out by Hiscock, Williams and Eardley \cite{Hiscock:1982pa}. They considered the formation of a shell-focusing singularity in a spherically symmetric Vaidya spacetime, with a self-similar region of collapsing null fluid interpolating between an initially Minkowskian spacetime and a final Schwarzschild geometry. Shell-focusing singularities \cite{Eardley:1978tr} are of particular interest in the context of cosmic censorship, as they can represent strong curvature singularities, unlike the generally weaker shell-crossing singularities \cite{PhysRevD.17.1485}. The authors of \cite{Hiscock:1982pa} considered a geometric configuration where the Cauchy horizon emerging from the singularity coincides with the event horizon of the final black hole. This \emph{marginally naked} configuration retains a complete future null infinity, permitting the standard construction of asymptotic outgoing modes and their comparison with the incoming vacuum. By tracing these modes backward in time and computing their Bogoliubov coefficients, they obtained a \emph{quasithermal particle spectrum} -- with a temperature that depends on the frequency of the emitted particle. In the high-frequency limit, the spectrum becomes thermal, but its temperature differs from the usual Hawking temperature. In a complementary two-dimensional analysis, they also found a positive divergence of the renormalized stress-energy flux on the Cauchy horizon, suggesting that semiclassical backreaction could be important for the formation of such singularities.

A central ingredient in the calculation by Hiscock \emph{et al.} is self-similarity. For a mass function linear in advanced time, the Vaidya spacetime admits a homothetic Killing vector
\begin{equation*}
    \xi = v\frac{\partial}{\partial v} + r\frac{\partial}{\partial r},\quad \nabla_{\mu}\xi_{\nu} + \nabla_{\nu}\xi_{\mu} = 2 g_{\mu\nu},
\end{equation*}
in the coordinates described in the next section. This symmetry facilitates the identification of the relevant null horizons and, crucially, allows the massless scalar wave equation to be separated despite the explicit time dependence of the geometry. An extension of this approach to electrically charged collapse is a natural pursuit. But it is not simply a matter of replacing the final Schwarzschild metric by Reissner--Nordstr\"om: one must also establish an appropriate homothetic structure in the charged Vaidya region and understand its causal structure. This geometric problem was addressed in an earlier work by three of the present authors \cite{Ghoshal:2026pdn}, in which homothetic Killing horizons in both spherically symmetric and rotating Vaidya-type spacetimes were investigated\footnote{For earlier studies of the self-similar Vaidya spacetime, see \cite{Waugh:1986jh, Lake:1991bff, Koh:2020hta, Ojako:2019gwc, Hiscock:1980ze, Hiscock:1982pa, Miyamoto:2010vn}.}. They showed that charged Vaidya geometries with suitable linear mass and charge profiles admit a homothetic Killing vector, and constructed the corresponding double-null description and horizon structure. Their analysis provide the geometric framework needed to extend the particle-creation calculation of \cite{Hiscock:1982pa} to charged collapse\footnote{See also \cite{Capuano:2024qhv, Bini:2026wdt, Guo:2026qoq} for recent studies of the geometric properties of dynamical horizons in Vaidya-type spacetimes.}.

In the present work, we study particle creation by a neutral, massless scalar field in a self-similar Reissner--Nordstr\"om--Vaidya spacetime. We take the mass and electric charge to vary linearly with advanced time in the collapsing region and merge this to an initially flat Minkowski spacetime and a final Reissner--Nordstr\"om (RN) black hole across hypersurfaces of constant advanced time. By arranging the Cauchy horizon to coincide with the outer event horizon, we retain a marginally naked configuration with a complete future null infinity.  This way, we can investigate the effect of the singularity on the outgoing radiation while retaining the usual asymptotic mode decomposition. Exploiting the homothetic symmetry, we separate the scalar wave equation, match its near-horizon and early-time solutions, and determine the Bogoliubov coefficients of the outgoing modes. We find a quasithermal spectrum very similar to \cite{Hiscock:1982pa}, with a characteristic temperature modified by the charged, self-similar collapse. When scattering by the singular region is neglected, the temperature shift can be expressed in terms of the geometric surface gravity associated with the homothetic Killing horizon; singularity-induced scattering introduces an additional frequency dependence. We also extend our analysis to a broader class of self-similar Husain-type Vaidya geometries \cite{Husain:1995bf}.

The notion of temperature for a dynamical horizon is an intriguing question. Several temperature concepts for Vaidya spacetimes arise from geometric analysis, although it remains unclear which of them might be deemed the thermodynamic temperature associated with a thermal particle spectrum \cite{Hayward:1993wb, Nielsen:2007ac, Cropp:2013zxi, Hammad:2018ddv}. Even in spacetimes admitting a homothetic Killing horizon (HKH), the notion of temperature is not unique, and the geometric and the thermodynamic temperature may differ \cite{Jacobson:1993pf, Nielsen:2017hxt, Koh:2020hta}.  To understand the thermal effects for spacetimes admitting HKHs, we first need to study particle creation by the Hawking process in a self-similar Vaidya spacetime. 
The particle spectrum obtained here shows that the Hawking temperature matches the conformally invariant surface gravity $\overline\kappa_1$ of the Cauchy horizon, rather than either of the other two candidate surface gravities a conformal Killing vector admits. Notably, this selection of $\overline\kappa_1$ gets related directly to the classical energy flux across that Cauchy horizon. Further, we obtain that the dependence of Hawking temperature on the surface gravity of the Cauchy horizon is maintained for a large class of accreting black holes. It includes the Husain type metrics as well.

Our results suggest that the temperature of the radiation observed at future null infinity need not be determined solely by the surface gravity of the final stationary black hole: it can retain information about the preceding dynamical collapse and its homothetic horizon structure. Our calculation concerns particle production on a prescribed background; determining the resulting backreaction on the singularity requires a separate analysis.

The remainder of the paper is organized as follows. In Sec. \ref{sec:geometry_basics} we review the charged self-similar Vaidya geometry, its homothetic Killing horizons, and its matching to the asymptotic regions. In Sec. \ref{sec:Hawking_rad} we derive the scalar modes and Bogoliubov coefficients and obtain the particle spectrum in the Reissner--Nordstr\"om--Vaidya model. Sec. \ref{sec:Husain-Vaidya_Hawking} discusses the extension to Husain-type Vaidya spacetimes, and in Sec. \ref{section_5}, the comprehensiveness of our findings has been demonstrated for a generic class of self-similar, spherically symmetric Vaidya spacetimes. We summarize our results and their implications in Sec. \ref{sec:conclude}. Technical details of the near-horizon Frobenius analysis are collected in Appendix \ref{app:Frobenius_RNV}.

\section{Maximal analytic extended charged self-similar
Vaidya solution} \label{sec:geometry_basics}

We consider the metric for the four-dimensional, spherically symmetric, charged Vaidya spacetime, that is, the Reissner–Nordström Vaidya (RNV) spacetime \cite{Bonnor:1970zz}
\begin{equation} \label{eq:metric_RNV}
\begin{split}
    ds^{2} &= g_{ab} dx^{a} dx^{b} = - f(v,r) \, dv^{2} + 2 dv\, dr \\ 
    & + r^{2} \left(d\theta^{2} + \sin^{2}\theta d\phi^{2} \right),\\ 
    \text{such that}& ~ f(v,r) =  1 - \frac{2 m(v)}{r} + \frac{q(v)^{2}}{r^{2}} \, ,
\end{split}
\end{equation}
where $-\infty < v < \infty$, and $r \geq 0$. The mass, $m(v)$, and the charge, $q(v)$, are chosen as functions of the advanced time, $v$, to be
\begin{equation} \label{mass_function}
    m(v) = \begin{cases}
        0,\quad v < 0\\
        \mu v,\quad 0 \leq v \leq v_{0}\\
        M,\quad v > v_{0},
    \end{cases}
\end{equation}
and \begin{equation}
    q(v) = \begin{cases}
        0,\quad v < 0\\
        q_{1} v,\quad 0 \leq v \leq v_{0}\\
        Q,\quad v > v_{0},
    \end{cases}
\end{equation}
where $\mu, q_{1},$ and $v_{0}$ are constants. $M$ and $Q$ are the mass and the charge of the final static RN black hole.  There are accretions of mass and charge at constant positive rates ($\mu, q_1 >0$) for a particular range of advanced time ($v=0$ to $v=v_0$). 

In the accreting phase $0\le v\le v_0$, the metric function $f(v,r)$ in Eq.~\eqref{eq:metric_RNV}, takes the Reissner--Nordstr\"om form for every value of $v$, with the instantaneous mass $m=\mu v$ and charge $q=q_1v$. Since the expansion of the outgoing radial null rays is proportional to $f$, the apparent horizons of this region lie at $f=0$, i.e.\footnote{For $\ell=\partial_v+\tfrac12 f\,\partial_r$, tangent to outgoing radial null geodesics, the expansion is $\theta_\ell=f/r$.}
\[
r_\pm(v)=v \left(\mu\pm\sqrt{\mu^2-q_1^2} \right).
\]
Throughout this work we take
\begin{equation}
0\le q_1<\mu ,\label{eq:phys}
\end{equation}
so that these apparent horizon radii are real, positive, and distinct at every $v$. Equivalently, the charge-to-mass ratio $q/m=q_1/\mu$, which is fixed in time due to self-similarity, is less than one for the infalling matter. In the following we will keep referring to this as the physical domain of our analysis.
It is known that for this choice, the spacetime described by Eq.~\eqref{eq:metric_RNV} admits a homothetic Killing vector field \cite{Ghoshal:2026pdn}
\begin{equation} \label{eq:CKV}
    \xi = v \frac{\partial}{\partial v} + r \frac{\partial}{\partial r},
\end{equation}
which satisfies the conformal Killing equation (CKE)
\begin{equation} \label{eq:cke}
    \mathcal{L}_{\xi} g_{ab} = \nabla_{a}\xi_{b} + \nabla_{b}\xi_{a} = 2 g_{ab}.
\end{equation}
We can exploit the conformal Killing symmetry to explicitly construct double-null coordinate systems in three spacetime.

\noindent \textbf{i. Minkowskian region $\left(v < 0 \right)$}

In the initial Minkowski region $\left(v < 0 \right)$, we define the coordinate
\begin{equation}
	U = v - 2r.
\end{equation}
The spacetime metric Eq.~\eqref{eq:metric_RNV} in this new coordinate is given by
\begin{equation} \label{minkowski_double_null}
	ds^{2} = -dU\, dv + r\left(U, v \right)^{2} \left(d\theta^{2} + \sin^{2}\theta d\phi^{2} \right).
\end{equation}

\noindent \textbf{ii. Null fluid (RNV) region $\left(0 \leq v \leq v_{0} \right)$}

In this region, we first adopt the new coordinates
\begin{equation} \label{zeta_z_coord_trans}
	z = \frac{v}{r},\quad \zeta = \ln v.
\end{equation}
The metric in this region then takes the form
\begin{equation} \label{RNV_null_fluid_metric}
\begin{split}
	ds^{2} =& e^{2\zeta} \bigg[-\left(1 - \frac{2}{z} - 2 \mu z + q_{1}^{2} z^{2} \right) d\zeta^{2} \\
    &- \frac{2}{z^{2}} d\zeta\, dz + \frac{1}{z^{2}} d\Omega_{2}^{2} \bigg],
\end{split}
\end{equation}
where $d\Omega_{2}^{2} = d\theta^{2} + \sin^{2}\theta d\phi^{2}$, is the metric on the unit two-sphere. We perform another coordinate transformation to
\begin{equation}
	\eta = \zeta - 2 z^*,
\end{equation}
such that
\begin{equation} \label{defz*}
	dz^{*} = \frac{dz}{-z^{2}\left(1 - \frac{2}{z} - 2 \mu z + q_{1}^{2} z^{2} \right)}.
\end{equation}
Finally, the spacetime metric can be expressed in the intended double null coordinates $\left(\zeta, \eta \right)$ as
\begin{equation}
	ds^{2}= e^{2\zeta} \left[-\left(1 - \frac{2}{z} - 2\mu z + q_{1}^{2} z^{2} \right) d\zeta\, d\eta + \frac{1}{z^{2}} d\Omega_{2}^{2} \right],
\end{equation}
where $z$ should be understood as an implicit function of $\left(\zeta, \eta \right)$.

The homothetic Killing horizons (HKH's), where the norm of the homothetic Killing vector (HKV) field in Eq.~\eqref{eq:CKV} vanishes, are defined by the zeros of $g_{\eta\zeta}$, that is 
\begin{equation} \label{eqz_cubic}
   q_{1}^{2}  z^{3} - 2\mu z^{2} + z- 2  = 0.
\end{equation}
This is a cubic equation in $z$, which admits three roots. Up to order $q_{1}^2$, they are given by
\begin{subequations}\label{eq:roots}
\begin{align}
z_1 &= \frac{2\mu}{q_1^2}-\frac{1}{2\mu}-\frac{(1-4\mu)\,q_1^2}{8\mu^3}
       +\mathcal{O}(q_1^4), \\
z_2 &= z_2^{(0)}+\frac{\big(z_2^{(0)}\big)^3}{s}\,q_1^2+\mathcal{O}(q_1^4), \\
z_3 &= z_3^{(0)}-\frac{\big(z_3^{(0)}\big)^3}{s}\,q_1^2+\mathcal{O}(q_1^4),
\end{align}
\end{subequations}
where $s\equiv\sqrt{1-16\mu}$ and $z_{2,3}^{(0)}=(1\pm s)/4\mu$.

The HKHs become physically plausible only if the roots of the cubic equation Eq.~\eqref {eqz_cubic} are real. The condition for having all real roots of Eq.~\eqref {eqz_cubic} in the $(\mu, q_1)$ parameter space is non-trivial. This is in contrast to the uncharged case \cite{Hiscock:1982pa}, where the corresponding requirement was $\mu\le1/16$. With $0<q_1<\mu$ [Eq.~\eqref{eq:phys}], a discriminant analysis shows that a region in the $(\mu, q_1)$ parameter space exists where all three roots are real, distinct and positive, $z_1>z_2>z_3>0$\footnote{This is true if and only if
\begin{equation}
0<\mu<\tfrac{2}{27},\qquad \max\{0, Q_-\}<q_1^2<\mu^2,
\label{eq:physical-region}
\end{equation}
where $Q_-=\big[18\mu-1-(1-12\mu)^{3/2}\big]/54$ is negative for $\mu<1/16$. As $q_1\to0$, $z_1\to\infty$ and the bound reduces to $\mu\le1/16$.}. In what follows, we work within this region of the parameter space.

The Kretschmann scalar for this metric is \cite{Ghoshal:2026pdn}
\begin{equation}
R^{abcd}R_{abcd}=e^{-4\zeta}\big(48\mu^2z^6-96\mu q_1^2z^7+56q_1^4z^8\big).
\end{equation}
Therefore, the curvature singularity is determined by where it diverges, i.e., at $z\to\infty$ ($r=0$, $v>0$) and as $\zeta\to-\infty$ at fixed $z>0$,
i.e.\ at the point $v=r=0$ where all HKHs meet. It is finite at every root $z_i$.

The tortoise-like coordinate, $z^*$ as in Eq.~\eqref{defz*}, is
\begin{equation}
\begin{split}
&q_1^2z^*=\frac{\ln z}{z_1z_2z_3}-\frac{\ln|z-z_1|}{z_1(z_1-z_2)(z_1-z_3)}\\
&+\frac{\ln|z-z_2|}{z_2(z_1-z_2)(z_2-z_3)}-\frac{\ln|z-z_3|}{z_3(z_1-z_3)(z_2-z_3)} .
\end{split}
\end{equation}
It diverges logarithmically at $z=0$ and at each root, $z^*\to-\infty$ at $z=0,z_2$ and $z^*\to+\infty$ at $z=z_1,z_3$. These are coordinate singularities of the $(\zeta,z^*)$ chart, marking the HKHs (and $z=0$, the boundary $v=0$ of the chart), not curvature singularities. The outermost HKH, at $z = z_{3}$, is also a Cauchy horizon.

To construct a model spacetime that becomes asymptotically flat in the far future, we truncate the homothetic RNV solution on the null hypersurface $v=v_0$ and join it to a suitable portion of a static, electrically charged RN spacetime. The mass $M$ and charge $Q$ of the resulting final black hole are chosen so that the Cauchy horizon located at $z=z_3$ coincides with the outer event horizon of the RN black hole, $r=r_+$
\begin{equation} \label{eq:gluing_condition}
    z_{3} = \frac{v_{0}}{r_{+}} = \frac{v_{0}}{M + \sqrt{M^{2} - Q^{2}}}.
\end{equation}

Matching a self-similar interior with $m\left(v \right) = \mu v$, and $q(v) = q_{1} v$ at $v = v_{0}$ onto a final black hole with $\left(M, Q \right)$ requires a thin null shell at $v_{0}$ carrying \[\Delta m = M - \mu v_{0},\quad \Delta q = Q - q_{1} v_{0}.\]
For arbitrary values of $M$ and $Q$, the spacetime may exhibit global naked singularities. The condition in Eq.~\eqref {eq:gluing_condition} indicates a marginally naked character of the spacetime. 
More generally, one can verify that the relative position of the
Cauchy horizon and the outer event horizon is set by the sign of
$z_3-v_0/r_+$: if $z_3<v_0/r_+$ then $r(z_3,v_0)>r_+$, so the Cauchy
horizon lies outside the outer event horizon (\emph{globally naked});
if $z_3>v_0/r_+$ then $r(z_3,v_0)<r_+$, so it lies inside
(\emph{locally naked}); and if $z_3=v_0/r_+$ then $r(z_3,v_0)=r_+$,
so the two horizons coincide, as in Eq.~\eqref{eq:gluing_condition}
(\emph{marginally naked}).

\noindent \textbf{iii. Static Reissner-Nordstr\"{o}m region $\left(v > v_{0} \right)$}

In the final charged black hole region, one considers the usual null coordinates
\begin{equation}
    u = v - 2 r_{*},
\end{equation}
where $r_{*}$ is the tortoise coordinate in the RN geometry
\begin{equation}
    dr_{*} = \frac{dr}{1 - \frac{2M}{r} + \frac{Q^{2}}{r^{2}}}.
\end{equation}
In these coordinates, the RN metric takes the known form
\begin{equation} \label{RN_double_null}
    ds^{2} = -\left(1 - \frac{2M}{r} + \frac{Q^{2}}{r^{2}} \right) du\, dv + r^{2} \left(d\theta^{2} + \sin^{2}\theta d\phi^{2} \right),
\end{equation}
where $r$ is an implicit function of $u$ and $v$.

In the Reissner-Nordstr\"{o}m exterior, the completeness of the future null infinity $\left(\mathscr{I}^{+} \right)$ is seen directly from the behavior of the retarded coordinate $u$ near the outer horizon. For a non-extremal black hole, we know that the tortoise coordinate is given by
\begin{equation} \label{tortoise_coordinate}
    r_{*} = r + \frac{1}{2\kappa_{+}} \ln \left|r - r_{+} \right| - \frac{1}{2\kappa_{-}} \ln \left|r - r_{-} \right|,
\end{equation}
with
\begin{equation}
    \kappa_{+} = \frac{r_{+} - r_{-}}{2 r_{+}^2},\quad \kappa_{-} = \frac{r_{+} - r_{-}}{2 r_{-}^2}.
\end{equation}
Therefore, along a fixed null surface $v = v_{0}$
\begin{equation}
\begin{split}
    u &= v_{0} - 2 r_{*} \\
    &= v_{0} - 2r - \frac{1}{\kappa_{+}} \ln \left|r - r_{+} \right| + \frac{1}{\kappa_{-}} \ln \left|r - r_{-} \right| \\
    &\xrightarrow{r \to r_{+}} + \infty,
\end{split}
\end{equation}
where $\kappa_+$ and $\kappa_-$ are surface gravities of a static RN black hole calculated at its outer and inner horizons, respectively. The Hawking temperature associated with the outer event horizon $r_+$ is given by 
\begin{equation} \label{def_hawking_temp_RN}
    T^{\mathrm{RN}}_{\mathrm{H}}= \frac{\kappa_+}{2 \pi}
\end{equation}
We assume the Boltzmann constant $k_B=1$ throughout this paper.

The outer event horizon corresponds to the limiting endpoint $u = +\infty$, rather than intersecting $\mathscr{I}^{+}$ at a finite retarded time. Consequently, the exterior future null infinity extends over the full range $-\infty < u < +\infty$, allowing the standard decomposition of outgoing fields into Fourier modes \cite{Hiscock:1982pa, Ghoshal:2026pdn}.
\section{Particle creation} \label{sec:Hawking_rad}

We consider the Klein-Gordon equation of a massless scalar field
\begin{equation} \label{eq:massless_KG_eqn}
    \nabla_{\alpha} \nabla^{\alpha} \Phi = 0,
\end{equation}
in the Resissner-Nordstr\"{o}m Vaidya geometry. The massless Klein-Gordon equation Eq.~\eqref{eq:massless_KG_eqn} naturally separates into ordinary differential equations in the Minkowski $\left(v < 0 \right)$ and the Reissner-Nordstr\"{o}m $\left(v > v_{0} \right)$ regions. Due to the existence of a homothetic Killing vector Eq.~\eqref {eq:CKV}, the scalar equation also admits a separation in the null fluid region $\left(0 \leq v \leq v_{0} \right)$. It is then possible to match the solutions of Eq.~\eqref{eq:massless_KG_eqn} across $v = 0$ and $v = v_{0}$, and study the spectrum of created particles at $\mathscr{I}^{+}$ by Hawking's method \cite{Hawking:1975vcx}.

The decomposition of a massless scalar field near $\mathscr{I}^{\pm}$ follows from the standard treatment in \cite{Hawking:1975vcx}. The normalized \emph{outgoing modes} near $\mathscr{I}^{+}$ can be expressed as
\begin{equation}
    p_{\omega l m} = N \omega^{-\frac{1}{2}} r^{-1} P_{\omega l} \left(r^* \right) e^{-i\omega u} Y_{lm} \left(\theta, \phi \right),
\end{equation}
where $N$ is a normalization constant, and $Y_{l m}\left(\theta, \phi \right)$ are the spherical harmonics. The radial functions $P_{\omega l} \left(r^{*} \right)$ approach constant values near infinity $\left(r^{*} \rightarrow +\infty \right)$ and near the outer event horizon $\left(r^{*} \rightarrow -\infty \right)$ \cite{Hawking:1975vcx}.

In the null fluid region, the scalar wave equation (\ref{eq:massless_KG_eqn}) admits a separation of variables in the ($\zeta,z$) coordinate system defined by Eqs. (\ref{zeta_z_coord_trans}) and (\ref{RNV_null_fluid_metric}) . The corresponding solutions take the form
\begin{equation} \label{null_scalar_field_eqn}
    q_{lm\sigma}= Q_{\sigma l}(z) \exp \left(\frac{\zeta  \sigma }{2}\right) Y_{lm}(\theta ,\phi ).
\end{equation}
where the functions $Q_{\sigma l}$ satisfy
\begin{equation} \label{Q_equation}
\begin{split}
    & z h(z)  Q''(z) +  \left(-2 {q_1}^2 z^3+\sigma +2 \mu  z^2\right) Q'(z) \\
    & + \left[\ell  (\ell +1)-\frac{\sigma }{z}\right] Q(z)=0
     \end{split}
\end{equation}
with
\begin{equation}\label{h_equation}
\begin{split}
    h(z)&=\left(-{q_1}^2 z^3+2 \mu  z^2-z+2\right) \\
    &= -q_1^2(z-z_1)(z-z_2)(z-z_3).
\end{split}
\end{equation}
Fortunately, it suffices for our purposes to determine the solutions of the Eq. (\ref{Q_equation}) only in the vicinity of the horizon ($z=z_3$) and near ($z=0$), corresponding to the Minkowski space boundary and past null infinity $\mathscr{I}^{-}$.

\noindent \textbf{i. Near $z=z_3$ :}\\
  We will use the Frobenius method here. Let us assume 
  \begin{equation} \label{Qz_eqn_1}
      Q(z) \sim |(z-z_3)|^s.
  \end{equation}
  The sign may be chosen such that the distance from the horizon remains positive, this choice does not influence the final results. Putting this value in equation (\ref{Q_equation}) and performing a Taylor series expansion around $z=z_3$, we obtain two values of $s$ considering the leading order contributions as follows:
 \begin{equation} \label{s1_eqn1}
     s_1=0,
 \end{equation}
 and 
 \begin{equation} \label{s2_eqn_1}
    s_2=1-\frac{2\mu z_3^2-2q_1^2z_3^3+\sigma}
     {z_3\left(-1-3q_1^2z_3^2+4\mu z_3\right)}. 
 \end{equation}
 Now, we impose the fact that $z_3$ is the smallest root of 
 \begin{equation} \label{root_condition_z3}
     -{q_1}^2 z^3+2 \mu  z^2-z+2=0
 \end{equation}
 Under this condition, the value of one Frobenius (the second one) exponent becomes
 \begin{equation} \label{s2_for_RNV}
   s_2=
\frac{\sigma+2}
     {2\left(\mu z_3^2-z_3+3\right)}  
 \end{equation}
 
 \noindent \textbf{ii. Near $z=0$ :}\\
 By the same Frobenius analysis, we assume that near $z=0$
 \begin{equation}
     Q(z) \sim z^s.
 \end{equation}
 Solving for Eq. (\ref{Q_equation}), we obtain the values of the exponents as
 \begin{equation} \label{frobenius_3}
     s_1=1, ~~~s_2=-\frac{\sigma}{2}.
 \end{equation}
At past null infinity $\mathscr I^-$, the incoming modes, for arbitrary $v$, take the asymptotic form
\begin{equation}
f_{\omega'lm}=N(\omega')^{-1/2}r^{-1}F_{\omega'l}(r)
e^{-i\omega'v}Y_{lm}(\theta,\phi),
\end{equation}
where $F_{\omega'l}(r)$ tends to a constant for $r\to\infty$. The outgoing field can then be expanded in terms of the incoming modes as
\begin{equation} \label{outgoing_wave_mode}
p_\omega=\int_0^\infty
\left(\alpha_{\omega\omega'}f_{\omega'}
+\beta_{\omega\omega'}\overline f_{\omega'}\right)d\omega',
\end{equation}
with the angular labels suppressed from this point onward.

The standard operator construction gives the expectation value of the number operator in the initial vacuum state:
\begin{equation} \label{number_operator}
\langle0_-|N_\omega|0_-\rangle
=\int_0^\infty |\beta_{\omega\omega'}|^2\,d\omega'.
\end{equation}
Consequently, the task is to determine the two Bogoliubov coefficients.

Two physically distinct scattering effects enter $\alpha_{\omega\omega'}$. One arises from propagation through the static Reissner–Nordström exterior, as in the ordinary Hawking calculation. The other occurs within the Vaidya (RNV) region, with particularly strong scattering near the curvature singularity. The latter is the new feature of the present model.

To obtain the coefficients, consider a unit-probability wave packet traced backward from $\mathscr I^+$ at late retarded times and large $r^*$. Near $\mathscr I^+$ it is approximately
\begin{equation}
p_\omega\simeq N\omega^{-1/2}r^{-1}e^{-i\omega u},
\end{equation}
where the normalization is chosen so that $P_\omega(r^*)\to1$ as $r^*\to+\infty$. Following the packet backward along the event horizon to $v=v_0$ gives, near the horizon,
\begin{equation}
p_\omega\simeq K_0\omega^{-1/2}e^{2i\omega r^*},
\end{equation}
where $K_0$ absorbs the normalization, the Schwarzschild scattering amplitude, and the limiting behavior of $r^{-1}P_\omega(r^*)$ as $r^*\to-\infty$ ($r\to r_+$).

Since the radial prefactor changes much more slowly close to the horizon than the exponential dependence, the definition of the tortoise coordinate (\ref{tortoise_coordinate}) allows the slowly varying pieces to be incorporated into another constant $K_1$. Thus, on $v=v_0$,
\begin{equation} \label{outgoing_1}
p_\omega\simeq K_1\omega^{-1/2}
\left(\frac{r}{r_+}-1\right)^{i\omega \kappa_+^{-1}},
\end{equation}
 where $\kappa_+$ is the surface gravity of the static RN black hole calculated at its outer event horizon $r_+$. Upon transforming this expression (\ref{outgoing_1}) to the $(\zeta,z)$ coordinates, we obtain the following,
\begin{equation} \label{outgoing_wave_v0}
p_\omega\simeq K_2\omega^{-1/2}
(z_3-z)^{i\omega \kappa_+^{-1}},
\end{equation}
where the horizon has been approached from a nearby $z$ less than $z_3$, and the remaining slowly varying factors have been absorbed into $K_2$.

Comparison with the near-horizon solutions in Eqs.~(\ref{null_scalar_field_eqn}) and (\ref{Qz_eqn_1})--(\ref{s2_eqn_1}) shows that the relevant solution has
\begin{equation}
\frac{\sigma+2}
     {2\left(\mu z_3^2-z_3+3\right)} =i\omega \kappa_+^{-1},
\end{equation}
or equivalently
\begin{equation}
\sigma=-2+2i\omega \kappa_+^{-1}\left(\mu z_3^2-z_3+3\right).
\end{equation}
The boundary condition is fixed by the $s=0$ branch in Eq.~(\ref{s1_eqn1}).

Near $v=0$, the most general form of the scalar solution may be written as
\begin{equation}
p_\omega\simeq
Ae^{\sigma\zeta/2}z^{-\sigma/2}
+Be^{\sigma\zeta/2}z,
\end{equation} 
or, using $(v,r)$ coordinates,
\begin{equation} \label{outgoing_wave_0}
p_\omega\simeq
Ar^{\sigma/2}+Br^{-1}v^{1+\sigma/2}.
\end{equation}
Tracing Eq.~(\ref{outgoing_wave_v0}) backward to this neighborhood and matching to Eq.~(\ref{outgoing_wave_0}) gives
\begin{equation} \label{outgoing_wave_matched}
p_\omega\simeq
A_\omega K_2\omega^{-1/2}r^{-1}r^{i\omega\chi}
+B_\omega K_2\omega^{-1/2}r^{-1}v^{i\omega\chi},
\end{equation}
where
\begin{equation}
\chi=\kappa_+^{-1}\left(\mu z_3^2-z_3+3\right).
\end{equation}
The first term in Eq. (\ref{outgoing_wave_matched}) represents the component transmitted through $v=0$, whereas the second describes the component scattered back from the vicinity of the singularity. The corresponding transmission and scattering amplitudes satisfy 
\begin{equation} \label{conservation_of_probability}
|A_\omega|^2-|B_\omega|^2=1
\end{equation}
by virtue of conservation of probability. The scattering coefficient $B_\omega$ decreases exponentially for sufficiently large $\omega$. After following the transmitted wave through $v=0$ and reflecting it at $r=0$, its form at $\mathscr I^-$, for small positive and negative $v$, is
\begin{equation} \label{tracing_transmitted_wave}
p_\omega\simeq
\begin{cases}
A'_\omega K_2\omega^{-1/2}r^{-1}
\exp\!\left(i\omega\chi\ln|v|\right), & v<0,\\[4pt]
B_\omega K_2\omega^{-1/2}r^{-1}
\exp\!\left(i\omega\chi\ln v\right), & v>0.
\end{cases}
\end{equation}
Here
\begin{equation} \label{A_omega}
A'_\omega=A_\omega 2^{-i\omega\chi}(-1)^{l+1},
\end{equation}
so that $|A'_\omega|=|A_\omega|$. 
The part of the wave on $\mathscr I^-$ for $v>0$, having been scattered by the singularity, is related to the $v<0$ portion by reflection together with the appropriate rescaling $B_\omega/A'_\omega$. Fourier transforming Eq.~(\ref{outgoing_wave_mode}) with respect to $v$ gives
\begin{equation}
\alpha_{\omega\omega'}
=(\omega')^{1/2}\int_{-\infty}^{\infty}
e^{i\omega'v}p_\omega\,dv,
\end{equation}
and
\begin{equation}
\beta_{\omega\omega'}
=(\omega')^{1/2}\int_{-\infty}^{\infty}
e^{-i\omega'v}p_\omega\,dv.
\end{equation}
Substitution of Eq.~(\ref{tracing_transmitted_wave}) into these transforms yields
\begin{equation}
\alpha_{\omega\omega'}=
K_2\left(\frac{\omega'}{\omega}\right)^{1/2}
\left(A'_\omega I_1+B_\omega I_2\right),
\end{equation}
and
\begin{equation}
\beta_{\omega\omega'}=
K_2\left(\frac{\omega'}{\omega}\right)^{1/2}
\left(A'_\omega I_3+B_\omega I_4\right),
\end{equation}
where
\begin{align}
I_1&=\int_{-\infty}^{0}e^{i\omega'v}
\exp(i\omega\chi\ln|v|)\,dv,
\\
I_2&=\int_0^\infty e^{i\omega'v}
\exp(i\omega\chi\ln v)\,dv,
\\
I_3&=\int_{-\infty}^{0}e^{-i\omega'v}
\exp(i\omega\chi\ln|v|)\,dv,
\\
I_4&=\int_0^\infty e^{-i\omega'v}
\exp(i\omega\chi\ln v)\,dv.
\end{align}
A change of integration variable from $v$ to $w=-v$, together with the symmetry of the wave profile, gives
\begin{equation}
I_2=I_3,
\end{equation}
and
\begin{equation}
I_4=I_1.
\end{equation}
The remaining integrals are the same Fourier transforms that occur in Hawking's original calculation. Therefore,
\begin{equation} \label{alpha_eqn}
\alpha_{\omega\omega'}=
f\left(-A'_\omega e^{\pi\omega\chi/2}
+B_\omega e^{-\pi\omega\chi/2}\right),
\end{equation}
\begin{equation} \label{beta_eqn}
\beta_{\omega\omega'}=
f\left(A'_\omega e^{-\pi\omega\chi/2}
-B_\omega e^{\pi\omega\chi/2}\right),
\end{equation}
where
\begin{equation}
f=i\left(\frac{\omega'}{\omega}\right)^{1/2}
K_2\Gamma(1+i\omega\chi)
\exp\!\left[(-1-i\omega\chi)\ln(\omega')\right].
\end{equation}

Let us consider first the case in which scattering by the singularity is negligible, $B_\omega\to0$. Then
\begin{equation}
|\alpha_{\omega\omega'}|^2
=e^{2\pi\omega\chi}|\beta_{\omega\omega'}|^2,
\end{equation}
which has the characteristic form of a thermal distribution with
\begin{equation}
T=(2\pi\chi)^{-1}.
\end{equation}
At the opposite formal extreme, in which transmission tends to zero and the singularity acts as a perfect reflector, one obtains
\begin{equation}
|\alpha_{\omega\omega'}|^2
=e^{-2\pi\omega\chi}|\beta_{\omega\omega'}|^2,
\end{equation}
corresponding formally to a negative temperature $T=-(2\pi\chi)^{-1}$. This limiting situation is not reached in the model because of the constraint in Eq.~(\ref{conservation_of_probability}), and the positive-temperature contribution remains dominant.

In the general case, Eqs.~(\ref{alpha_eqn}) and (\ref{beta_eqn}) imply
\begin{equation} \label{alpha_beta_relation}
|\alpha_{\omega\omega'}|^2
=
\frac{\left|A'_\omega e^{\pi\omega\chi/2}
-B_\omega e^{-\pi\omega\chi/2}\right|^2}
{\left|A'_\omega e^{-\pi\omega\chi/2}
-B_\omega e^{\pi\omega\chi/2}\right|^2}
~|\beta_{\omega\omega'}|^2.
\end{equation}

\begin{figure}[t]
    \centering
    \includegraphics[width=\columnwidth]{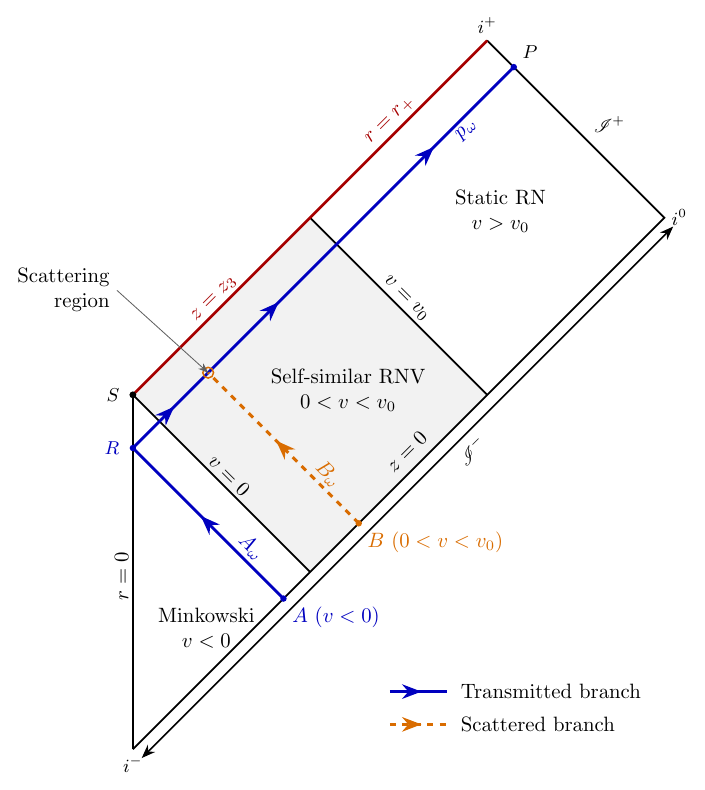}
    \caption{Penrose diagram of the marginally naked self-similar Reissner–Nordstr\"{o}m–Vaidya collapse, illustrating the propagation of a scalar mode. $S :(v=0, r=0)$ is the shell-focusing singularity.}
    \label{fig:Penrose}
\end{figure}

Probability conservation is expressed through
\begin{equation}
\int_0^\infty
\left(|\alpha_{\omega\omega'}|^2
-|\beta_{\omega\omega'}|^2\right)d\omega'
=\Gamma_\omega,
\end{equation}
where $\Gamma_\omega$ is the transmission probability for a mode of frequency $\omega$ propagated backward from $\mathscr I^+$ through the Reissner–Nordström exterior and the low-curvature part of the Vaidya region. In Fig.~\ref{fig:Penrose}, we show the propagation of the scalar mode, distinguishing between the transmitted and scattered components.

Combining Eqs.~(\ref{number_operator}), (\ref{conservation_of_probability}), (\ref{A_omega}), and (\ref{alpha_beta_relation}), the number spectrum becomes
\begin{equation} \label{spectrum_1}
N_\omega=
\frac{\Gamma_\omega}{e^{2\pi\omega\chi}-1}
\left|1-C_\omega e^{\pi\omega\chi}\right|^2,
\end{equation}
where
\begin{equation}
C_\omega=\frac{B_\omega}{A'_\omega},
\qquad |C_\omega|<1.
\end{equation}
It is useful to introduce an effective, frequency-dependent temperature $T(\omega)$ such that the same spectrum can be written in thermal form:
\begin{equation} \label{thermal_spectrum_RNV}
T(\omega)=
\frac{\omega}{
\ln\!\left[
1+(e^{2\pi\omega\chi}-1)
\left|1-C_\omega e^{\pi\omega\chi}\right|^{-2}
\right]},
\end{equation}
so that
\begin{equation} \label{spectrum_2}
N_\omega=
\frac{\Gamma_\omega}{\exp\left[\omega/T(\omega)\right]-1}.
\end{equation}
Eqs~(\ref{spectrum_1})--(\ref{spectrum_2}) summarize the main result of this part of the analysis. In the semiclassical description, the late-time emission is modified by the marginally naked singularity created at the formation of the event horizon. Even after neglecting singularity-induced scattering ($C_\omega=0$), the temperature is not exactly the usual Hawking value computed at the outer horizon -- instead it is multiplied by a constant factor
\begin{equation} \label{temparature_1}
\begin{split}
T=(2\pi\chi)^{-1}
&= \frac{\kappa_+}{2 \pi} \left(\mu  z_3^2-z_3+3 \right)^{-1}\\ &=
T^{\mathrm{RN}}_{\mathrm{H}}\left(\mu  z_3^2-z_3+3 \right)^{-1} \, 
\end{split}
\end{equation}
where $T^{\mathrm{RN}}_{\mathrm{H}}$ was defined in Eq.\eqref{def_hawking_temp_RN}.

Let us now relate the thermodynamic Hawking temperature calculated above to the geometric temperature of the homothetic Killing horizon. To do this, we first note that in the RHS of Eq.~\eqref{temparature_1}, the denominator, i.e., $\mu z_3^2-z_3+3$, is not just an algebraic artifact. Rather, as we now show, it is the magnitude of a geometric surface gravity associated with the homothetic Killing horizon itself. Recall that a conformal Killing vector field $\overline\xi^a$ admits a surface gravity $\overline\kappa_1$ by 
\begin{equation} \label{def_kappa_1}
\overline\nabla_a\!\left(\overline\xi^b\overline\xi_b\right)=-2\,\overline\kappa_1\,\overline\xi_a \, ,
\end{equation}
defined at a horizon where the norm of $\xi$ vanishes. Here $\overline\xi^a$ is the homothetic Killing vector in Eq.~\eqref{eq:CKV}, 
which in the $(\zeta,z,\theta,\phi)$ coordinate system of Eq.~\eqref{zeta_z_coord_trans}, takes the simple form
\begin{equation}
\overline\xi^a=\{1,0,0,0\} \, .
\end{equation}
Using the metric in Eq.~\eqref{RNV_null_fluid_metric} we get \begin{equation}
\begin{split}
\overline\xi_\zeta=&-F(z)\, ,~~ \overline\xi_z=-1/z^2 \, , \\
\text{with} \quad  &F(z)=1-2/z-2\mu z+q_1^2z^2 \,,
\end{split}
\end{equation}
so that the norm $\overline\xi^b\overline\xi_b=-F(z)$ vanishes exactly at the roots of Eq.~\eqref{eqz_cubic}, as expected for a homothetic Killing horizon. The $z$-component of Eq.~\eqref{def_kappa_1} then gives
\begin{equation}
\overline\kappa_1(z)=-\frac12z^2F'(z),
\end{equation}
and evaluating at a root $z_i$ of Eq.~\eqref{eqz_cubic} this reduces to
\begin{equation}
\overline\kappa_1(z_i)=\mu z_i^2-q_1^2z_i^3-1=-(\mu z_i^2-z_i+3).
\end{equation}
At $z=z_3$, this is precisely the quantity appearing in Eq.~\eqref{temparature_1}, namely,
\begin{equation} \label{kappa1_RNV}
\mu z_3^2-z_3+3=|\overline\kappa_1|,
\end{equation}
so the denominator term on the RHS of Eq.~\eqref{temparature_1} is exactly the magnitude of the conformally invariant surface gravity of the Cauchy horizon defined according to Eq.~\eqref{def_kappa_1}.

The surface gravity associated with a Cauchy horizon is typically negative owing to the sign of the derivative of the metric function $F$ at the horizon. Its absolute value is therefore taken when defining a non-negative Hawking temperature. In the present geometry, $\overline{\kappa}_1$ is evaluated at the outer HKH, which serves as a Cauchy horizon and coincides with the outer event horizon of the final static RN geometry. The apparent ambiguity in the sign of the surface gravity can be understood from the inverse dependence of the coordinate $z$ on the radial coordinate $r$.

Therefore, Eq.~\eqref{temparature_1} can be rewritten as,
\begin{equation} \label{temparature_2}
T=(2\pi\chi)^{-1}=\frac{\kappa_+}{2\pi}\,|\overline\kappa_1^{-1}|.
\end{equation}
This small analysis provides us with a geometric notion of the temperature.

Although a conformal Killing vector assigns three surface gravities, $\overline\kappa_1$, $\overline\kappa_2$ and $\overline\kappa_3$, to a homothetic horizon \cite{Jacobson:1993pf, sultana2004conformal,nielsen2014revisiting, Nielsen:2017hxt} (see also \S~II(B) of \cite{Ghoshal:2026pdn} for the corresponding definitions), it is important to note that the mode-matching calculation above selects $\overline\kappa_1$, rather than $\overline\kappa_2$ or $\overline\kappa_3$. This is not a mere coincidence, and an underlying principle can account for this curious outcome. Note that a conformal Killing vector (CKV) satisfies
\begin{equation}
\overline\nabla_a\overline\xi_b+\overline\nabla_b\overline\xi_a=2\lambda\,\overline g_{ab},
\end{equation}
(c.f. Eq.~(2) of \cite{Ghoshal:2026pdn}), and the three surface gravities are related to $\lambda$ by
\begin{equation}
\overline \kappa_1=\kappa_1, \qquad \overline \kappa_2=\overline\kappa_1+2\lambda, \qquad
\overline \kappa_3=\overline\kappa_1+\lambda,
\end{equation}
(Eqs.~(11) and (12) of \cite{Ghoshal:2026pdn}). Here $\overline\kappa_1=\kappa_1$ states the invariance directly. Unlike $\overline\kappa_2$ and $\overline\kappa_3$, both of which depend explicitly on $\lambda$, $\overline\kappa_1$ takes the same value whether computed in the conformal frame or the physical one. This is precisely why $\overline\kappa_1$ is identified as the conformally invariant surface gravity among the three \cite{Nielsen:2017hxt, Ghoshal:2026pdn}. The same point can be seen from how the three quantities respond to the rescaling $\overline\xi^a\to c\,\overline\xi^a$, which rescales $\lambda\to c\,\lambda$, under which $\overline\kappa_2$ and $\overline\kappa_3$ both shift, while $\overline\kappa_1$, carrying no $\lambda$-dependence at all, does not.

In our view, this independence from $\lambda$ is the underlying reason the mode-matching analysis of this section selects $\overline\kappa_1$. This is indeed expected: the wave-equation exponent leading to Eq.~\eqref{temparature_1} is a physical quantity with no reference to any such rescaling, so only $\overline\kappa_1$ (the one candidate free of it) could have matched it, while $\overline\kappa_2$ and $\overline\kappa_3$ could not.

A second, independent justification for selecting $\overline\kappa_1$ over $\overline\kappa_2$ and $\overline\kappa_3$ in Eq.~\eqref{temparature_2} can be given. Note that these three quantities are defined purely from the homothety and the horizon where their norm vanishes, so they exist equally well in the uncharged case. However, the authors of \cite{Hiscock:1982pa} never framed their result in these geometric terms. Therefore, understanding this issue in the limit $q_1\to0$ should be a genuine and independent consistency check for the selection of $\overline\kappa_1$. Notably, an appearance of $\overline\kappa_2$ or $\overline\kappa_3$ in place of $\overline\kappa_1$ in Eq.~\eqref{temparature_2} would predict, respectively, a colder emission than the final black hole or one several times hotter. However, \cite{Hiscock:1982pa} found that, in the high-frequency (when scattering is negligible) limit, the effective temperature is always \emph{greater} than the Hawking temperature of the final black hole. Explicitly, $T_\infty/T_{\rm RN}=(1+s)/(2s)$ with $s=\sqrt{1-16\mu}$, throughout the physical range of $\mu$. Comparing this with the two alternative predictions above, we immediately encounter a contradiction for $\overline\kappa_2$, and its prediction of a colder emission is ruled out outright. Even for $\overline\kappa_3$, which at least predicts a hotter emission in the right direction, the specific ratio it implies does not match the one obtained in \cite{Hiscock:1982pa}. By contrast, our own $q_1\to0$ limit of Eq.~\eqref{temparature_2} reduces exactly to this same formula, confirming that it is $\overline\kappa_1$ that reproduces the result of \cite{Hiscock:1982pa} precisely.

It is also worth noting that this selection of $\overline\kappa_1$ is not specific to RNV. We establish this feature in  Sec.~\ref{sec:Husain-Vaidya_Hawking} and Sec.~\ref{section_5} in full generality for any self-similar spherically symmetric collapse.

Next, we note that the temperature in Eq.~\eqref{temparature_2} diverges as $|\overline\kappa_1| = \mu  z_3^2-z_3+3 \rightarrow 0$. This is not the parameter value at which the homothetic Killing horizons merge, as in \cite{Hiscock:1982pa}. Moreover, Eq. (\ref{temparature_2}) clearly suggests that if scattering by the singularity is omitted, the resulting temperature is larger than the Hawking temperature, i.e.,
\begin{equation} \label{rel_T_Th}
    T>T_H^{\rm RN} \, ,
\end{equation}
if and only if
\begin{equation} \label{condition_2_mu_q1}
    \mu  z_3^2-z_3+3 < 1 \implies \mu>q_1^2 z_3 ~~\text{(using Eq.~\eqref{root_condition_z3})}
\end{equation} 
Let us explain in detail why the condition in Eq. \eqref{condition_2_mu_q1} holds throughout the physical domain $0<q_1<\mu$ of Eq. \eqref{eq:phys} -- which we have used in our analysis. Using this, we can get
\begin{equation} \label{rel_mu_q1_1}
\mu-q_1^2z_3>\mu-\mu^2z_3=\mu(1-\mu z_3).
\end{equation}
As shown in Appendix~\ref{app:z3-bound}, the condition $0<q_1<\mu$ forces $0<\mu<2/27$ and $z_3<9/2$ throughout this range, so $\mu z_3<4.5\mu<\tfrac13$, and hence $\mu-\mu^2z_3>\tfrac23\mu>0$. Thus we get $\mu>q_1^2z_3$, as in Eq.~\eqref{condition_2_mu_q1}, which leads us to $T>T_H^{\rm RN}$, Eq.~\eqref{rel_T_Th}. Note that this condition holds unconditionally on every point of the physical domain Eq.~\eqref{eq:phys}, and is not just an observation checked case by case.

The physical content of the condition in Eq.~\eqref{condition_2_mu_q1} can be related to the positivity of the classical energy flux of the infalling charged null fluid across the Cauchy horizon. The relevant component of the Einstein tensor reads
\begin{equation}
    G^r{}_v=-\tfrac1r \partial_vf(v,r),
\end{equation}
for the metric in Eq.~\eqref{eq:metric_RNV} with the mass and the charge functions given by $m=\mu v$, $q=q_1v.$  Next, we write the infalling null fluid's stress tensor as
\begin{equation}
    T_{ab}=\mu_{\rm flux}\,n_an_b,
\end{equation}
the Maxwell field does not contribute to this component \cite{Tarafdar:2022rzz}. The Einstein equation then leads to
\begin{equation}
    8\pi\mu_{\rm flux}=-\tfrac1r\partial_vf(v,r).
\end{equation}
With $f=f(z)=1-2\mu z+q_1^2z^2$ (specific to the RNV case), this gives (using the coordinate transformation Eq.~\eqref{zeta_z_coord_trans})
\begin{equation}
\mu_{\rm flux}(z)=\frac{z^2(\mu-q_1^2z)}{4\pi v^2},
\end{equation}
so $\mu>q_1^2z_3$ is exactly the statement that 
\begin{equation}
    \mu_{\rm flux}(z_3)>0 \, ,
\end{equation}
i.e., that the classical energy flux of the infalling charged null fluid is positive at the Cauchy horizon. This is exactly the criterion of Eq.~\eqref{condition_2_mu_q1}. In the absence of scattering, $T>T_H^{\rm RN}$ holds in Eq.~\eqref{rel_T_Th} if and only if this flux is positive. 

Both the selection of $\overline\kappa_1$ over $\overline\kappa_2,\overline\kappa_3$ in Eq.~\eqref{temparature_2}, and the flux identification above are special cases of a single general result, established independently in Secs.~\ref{sec:Husain-Vaidya_Hawking} and \ref{section_5} (see in particular \S\ref{subsec_flux}). For the Husain-Vaidya class, and more generally for any self-similar spherically symmetric collapse with  $h(z)$, the wave-equation exponent at every homothetic horizon equals $\tilde\kappa_1(z_i)$ (Eq.~\eqref{eq:s2}), and equivalently equals $1-4\pi v_i^2\mu_{\rm flux}(z_i)$ (Eq.~\eqref{eq:kappa-is-k}). The computations in the present section are a special case, applied to RNV. This generality is one of the central findings of this paper.

Once scattering is retained, however, the effective temperature $T(\omega)$ can lie either above or below $T_H^{\rm RN}$. The fact that the spectrum retains a thermal form under a temperature rescaling is closely related to the spacetime's homothetic symmetry. By contrast, non-homothetic Vaidya geometries need not preserve this simple thermal scaling. Whether the flux identification above extends to this full scattering-corrected $T(\omega)$ is left for future.

\section{Particle Creation in Husain-Vaidya Spacetime} \label{sec:Husain-Vaidya_Hawking}

Now we are going to consider a general category of spherically symmetric self-similar Vaidya metrics as our model spacetime given by \cite{Husain:1995bf, PhysRevD.95.124033},
\begin{equation} \label{eq:metric_HV}
    \begin{split}
    ds^{2} &= g_{ab} dx^{a} dx^{b} = - f(v,r) \, dv^{2} + 2 dv\, dr \\ 
    & + r^{2} \left(d\theta^{2} + \sin^{2}\theta d\phi^{2} \right),\\ 
    \text{such that}& ~ f(v,r) =  1 - \frac{2 m(v)}{r} + \frac{\alpha(v)^{2 n}}{r^{2n}} \, ,
\end{split}
\end{equation}
Here $\alpha(v)$ is a generic charge, a linear function of advanced null time $v$, so that the spacetime contains CKH's \cite{Ghoshal:2026pdn}. $n$ is an arbitrary integer $(n \geq 1)$. For $n=1$, $\alpha(v)$ corresponds to the electric charge $q(v)$ and the metric (\ref{eq:metric_HV}) reduces to the previous RNV case (\ref{eq:metric_RNV}). The mass function profile is the same as Eq. (\ref{mass_function}), and the generic charge function $\alpha(v)$ will be given by
\begin{equation}
    \alpha(v) = \begin{cases}
        0,\quad v < 0\\
        \alpha_{1} v,\quad 0 \leq v \leq v_{0}\\
        \alpha_0,\quad v > v_{0}.
    \end{cases}
\end{equation}
$\alpha_0$ is the generic charge of a static Husain-type metric. For a physically acceptable horizon solution, therefore, in the double-null coordinate formulation, the metric will be identical to the previous case, Eq. (\ref{minkowski_double_null}) in the Minkowski region $(v<0)$. In the advanced time segment ($v> v_{0}$), the metric will be similar to Eq. (\ref{RN_double_null}) with the electric charge and its associated powers replaced by those of the generic charge $\alpha_0$,
\begin{equation} \label{HM_double_null}
    ds^{2} = -\left(1 - \frac{2M}{r} + \frac{\alpha_0^{2n}}{r^{2n}} \right) du\, dv + r^{2} \left(d\theta^{2} + \sin^{2}\theta d\phi^{2} \right).
\end{equation}

\noindent \textbf{ Null fluid region $\left(0 \leq v \leq v_{0} \right)$} :

Again, in this region, we  adopt the $z$ coordinate identical to Eq. \eqref{zeta_z_coord_trans}
\begin{equation}
	z = \frac{v}{r},\quad \zeta = \ln v.
\end{equation}
The metric in this region then takes the form
\begin{equation} \label{HV_null_fluid_metric}
\begin{split}
	ds^{2} =& e^{2\zeta} \bigg[-\left(1 - \frac{2}{z} - 2 \mu z + \alpha_{1}^{2n} z^{2n} \right) d\zeta^{2} \\
    &- \frac{2}{z^{2}} d\zeta\, dz + \frac{1}{z^{2}} d\Omega_{2}^{2} \bigg],
    \end{split}
\end{equation}
 Then, performing another coordinate transformation 
\begin{equation}
	\eta = \zeta - 2 z^*,
\end{equation}
such that
\begin{equation}
	dz^{*} = \frac{dz}{-z^{2}\left(1 - \frac{2}{z} - 2 \mu z + \alpha_{1}^{2n} z^{2n} \right)}.
\end{equation}
Finally  in  double null coordinates, $\left(\zeta, \eta \right)$ 
\begin{equation}
	ds^{2}= e^{2\zeta} \left[-\left(1 - \frac{2}{z} - 2\mu z + \alpha_{1}^{2n} z^{2n} \right) d\zeta\, d\eta + \frac{1}{z^{2}} d\Omega_{2}^{2} \right],
\end{equation}
where $z$ should be understood as an implicit function of $\left(\zeta, \eta \right)$.

The homothetic Killing horizons, where the norm of the homothetic Killing vector (HKV) field in Eq.~\eqref{eq:CKV} (admitted by the Husain-Vaidya metric also ) vanishes, are defined by the zeros of $g_{\eta\zeta}$
\begin{equation} \label{HV_z_eqn}
  \alpha_{1}^{2n}  z^{2n+1} - 2\mu z^{2} + z- 2 = 0.
\end{equation}
This is an equation of $(2n+1)$ order in $z$, which has ($2n+1$) solutions.
If we consider $z_{2n+1}$ to be the smallest root of Eq. (\ref{HV_z_eqn}), then it will be the outermost homothetic Killing horizon and also a Cauchy horizon. As we require the model spacetime to be asymptotically flat in the distant future, the homothetic Husain Vaidya (HV) solution will be cut along the null surface $v = v_{0}$ and attached to a portion of a generically charged static Husain type spacetime. The mass, $M$, and the generic charge, $\alpha_0$ of the static Husain type black hole ($v_0>0$) are chosen such that the Cauchy horizon, $z_{2n+1}$, is merged with its outer event horizon, $r = r_{2n}$,
\begin{equation} \label{eq:gluing_condition_HV}
    z_{2n+1} = \frac{v_{0}}{r_{2n}} ,
\end{equation}
giving the marginally naked character of the singularity.

If we repeat the whole particle creation analysis of the previous section (\ref{sec:Hawking_rad}) in this HV spacetime, we obtain the same results: a frequency-dependent thermal spectrum as in Eq. (\ref{thermal_spectrum_RNV}). In the present case 
\begin{equation} \label{eqchi}
    \chi=(\kappa_{2n})^{-1} [(2n-1)\mu  z_{2n+1}^2-nz_{2n+1}+(2n+1)]
\end{equation}
 where $\kappa_{2n}$ is the surface gravity of the static Husain type black hole calculated at its outermost event horizon $r_{2n}$. Then for zero scattering contribution ($C_\omega=0$), the shifted Hawking temperature (Eqs. \ref{temparature_1} and \ref{temparature_2}) will be given by
 \begin{equation} \label{eq_T_Husain}
 \begin{split}
   T&=(2\pi\chi)^{-1} \\
&= \frac{\kappa_{2n}}{2 \pi}[(2n-1)\mu  z_{2n+1}^2-nz_{2n+1}+(2n+1)]^{-1}
\end{split}
\end{equation} 
To understand the second quantity inside the square bracket in the above equation, we need to find the roots of Eq.~\eqref{HV_z_eqn}, i.e. the locations of the homothetic Killing horizons. This is very difficult to handle analytically for all acceptable values of $n$ and for all orders in $\alpha_1$. We computed for $n=2 ~\text{and}~3$, keeping the terms up to $\mathcal{O}\left(\alpha_1^{2n} \right)$. The result agrees, up to $\mathcal{O}\left(\alpha_1^{2n} \right)$, with the absolute value of the conformally invariant surface gravity defined in Eq.~\eqref{def_kappa_1}. The latter is evaluated for the null fluid (HV) metric \eqref{HV_null_fluid_metric} at the outer HKH, corresponding to the smallest root of Eq.~\eqref{HV_z_eqn}. For the Husain–Vaidya geometry, we thus obtain
 \begin{align}
      \label{Husain_kappa}
  |\overline{\kappa}_1^{\mathrm{HV}}|&=  (2n-1)\mu  z_{2n+1}^2-nz_{2n+1}+(2n+1)\\ \nonumber \implies T &= \frac{\kappa_{2n}}{2 \pi}~|\overline{\kappa}_1^{HV}|^{-1}.
 \end{align}
 It is expected that this equivalence holds for every value of $n$ and every order of $\alpha_1$. In fact, as we demonstrate below, this relation can be established analytically for a metric in the Husain class without resorting to a perturbative expansion in $\alpha_1$ (see Eq.~\eqref{eq:husain-exact}).

\section{Universality of the radial equation for self-similar collapse} \label{section_5}
In this section, we show that the mode equation derived separately for RNV (Eqs.~\eqref{null_scalar_field_eqn}-\eqref{h_equation}) and for the Husain class (Eq.~\eqref{HV_z_eqn}) follows from a single framework that describes \emph{any} self-similar Vaidya-type collapse, not only these two cases. We explain that, in specific cases, these mode equations follow from a single equation determined by a single function $h(z)$. We derive this equation and its exponents at a homothetic horizon and at $z=0$ directly using self-similarity. Next we demonstrate the uncharged Schwarzschild Vaidya, RNV and Husain cases as three choices of $h(z)$ and we show that at every horizon and for every choice of $h(z)$, the resulting exponent is identically the surface gravity already fixed independently by the classical energy flux of the infalling fluid.

Self-similarity ensures that the function $f$, in the ansatz for the metric
\begin{equation} \label{VaidyaMetric}
ds^2=-f(v,r)\,dv^2+2\,dv\,dr+r^2d\Omega_2^2 ,
\end{equation}
reduces from a function of two variables to a function of one. The homothetic Killing vector $\xi$ (in Eq.~\eqref{eq:CKV}) satisfies conformal Killing equation (Eq.~\eqref{eq:cke}). As a consequence, under $(v,r)\to(\lambda v,\lambda r)$ the metric scales uniformly by $\lambda^2$. In the ansatz in Eq.~\eqref{VaidyaMetric}, the $dv\,dr$ and $r^2d\Omega_2^2$ terms already scale as $\lambda^2$ for \emph{any} $f$. From homotheticity, we learn that $f \left(v, r\right)$ itself has to be scale invariant
\[f(\lambda v,\lambda r)=f(v,r).\]
Therefore, $f$ can depend on $v,r$ only through the ratio $z=v/r$. Changing coordinates to $\zeta=\ln v$, $z=v/r$ (Eq.~\eqref{zeta_z_coord_trans}) makes this manifest. As a result, we now get $\xi=\partial_\zeta$, and $v^2=e^{2\zeta}$ factors out of every term in the metric, leaving a bracket that depends on $z$ alone.  Therefore, every metric considered in this paper, and every self-similar Vaidya-type collapse more generally, is of the form
\begin{equation}
ds^2=e^{2\zeta}\!\left[-F(z)\,d\zeta^2-\frac{2}{z^2}d\zeta\,dz
+\frac{1}{z^2}d\Omega_2^2\right]\!,
\label{eq:gen-metric}
\end{equation}
for \emph{any} self-similar profile $f(v/r)$ in Eq.~\eqref{VaidyaMetric} with $F(z)=f(z)-2/z$. We will impose no further restrictions on $f$ in the following analysis. Let us define 
\begin{equation} \label{rel_h_F}
h(z)\equiv -zF(z) \, ,    
\end{equation}
so that the homothetic Killing horizons are the zeros of $h$.

We use the standard Klein-Gordon equation
\begin{equation*}
\Box\Phi=\frac{1}{\sqrt{-g}}\,\partial_a\big(\sqrt{-g}\,g^{ab}\partial_b\Phi\big) \, ,
\end{equation*}
and write $\Phi=\chi(\zeta,z)\, Y_{lm}(\theta,\varphi)$, so that the angular part contributes its eigenvalue $-\ell(\ell+1)$ to obtain \footnote{In deriving this equation in Eq.~\eqref{eq:BoxPhi}, we have used the inverse metric components $g^{\zeta\zeta}=0$, $g^{\zeta z}=-z^2e^{-2\zeta}$,
$g^{zz}=z^4Fe^{-2\zeta}$, and $\sqrt{-g}=e^{4\zeta}z^{-4}\sin\theta$.}
\begin{equation} \label{eq:BoxPhi}
\begin{split}
\frac{\sqrt{-g}}{\sin\theta}\,\Box\Phi=\;
&-\partial_\zeta\!\Big(\frac{e^{2\zeta}}{z^2}\partial_z\chi\Big)
-\partial_z\!\Big(\frac{e^{2\zeta}}{z^2}\partial_\zeta\chi\Big)\\
&+\partial_z\big(e^{2\zeta}F\,\partial_z\chi\big)
-\frac{e^{2\zeta}}{z^2}\,\ell(\ell+1)\,\chi .
\end{split}
\end{equation}
Substituting $\chi=Q(z)e^{\zeta\sigma/2}$, each term in Eq.~\eqref{eq:BoxPhi} reduces to a function of $z$ alone. Next we collect them, and using $-z^3F=z^2h$, $-z^3F'=z^2h'-zh$ (following from Eq.~\eqref{rel_h_F}), we obtain
\begin{equation}
\begin{split}
z\,h(z)\,Q''(z)+\big[\sigma+2-h(z)+zh'(z)\big]\,Q'(z)&\\
{}+\Big[\ell(\ell+1)-\frac{\sigma}{z}\Big]Q(z)&=0 .
\end{split}
\label{eq:general}
\end{equation}
It is important to note that this holds for any $F(z)$. As an example, Eqs.~~\eqref{null_scalar_field_eqn}-\eqref{h_equation} are one special case $h=-q_1^2z^3+2\mu z^2-z+2$, namely, for RNV.

Let us discuss two consequences that do not require any specification of the functional form of $h$. First, at a simple root $z_i$ of
$h(z)=0$ (a homothetic horizon), $zh\simeq z_ih'(z_i)(z-z_i)$, so
$Q(z)\sim(z-z_i)^s$ has
\begin{equation}
\begin{split}
s_1=&0 \, , \quad 
s_2 = - \frac{\sigma+2}{z_ih'(z_i)} \, .
\label{eq:s20}
\end{split}
\end{equation}
At this stage, we can read off $\overline\kappa_1(z_i)$ from the exponent $s_2$ as 
\begin{equation}
\begin{split}
\overline\kappa_1(z_i)\equiv&-\tfrac12z_ih'(z_i) \, .
\label{eq:s2}
\end{split}
\end{equation}
We can also derive $\overline\kappa_1(z_i)$ independently from the general definition in Eq.~\eqref{def_kappa_1}, as we did explicitly for RNV. This calculation will enable us to identify the modulus of $\overline\kappa_1(z_i)$ as the conformally invariant surface gravity. This is justified below.

Note that $\overline\xi_z=-1/z^2$ follows directly from the metric Eq.~\eqref{eq:gen-metric}, independent of the profile. Then, the $z$-component of Eq.~\eqref{def_kappa_1}, using $h(z)\equiv-zF(z)$ from Eq.~\eqref{rel_h_F} and evaluating at a root $z_i$ of $h(z_i)=0$, will lead us to 
\begin{equation}
\overline\kappa_1(z_i) =  \tfrac12\,z_i\,h'(z_i) \, .
\label{eq:kappa1_general_h_root}
\end{equation}
Therefore, up to the overall sign, the quantity read off from the exponent $s_2$ is precisely the conformally invariant surface gravity derived independently from the geometric definition. As we will show below, this is also exactly the quantity already named the Cauchy-horizon surface gravity for RNV, as $\overline\kappa_1$ via Eq.~\eqref{kappa1_RNV}, and for the Husain class, as $\tilde\kappa_1$ via Eq.~\eqref{Husain_kappa}. 

Second, at $z=0$, if $f$ is regular there ($h(0)=2$, true for every profile in this paper), Eq.~\eqref{eq:general} degenerates to $2zQ''(z)+\sigma Q'(z)+(\ell(\ell+1)-\sigma/z)Q(z)\simeq0$, with indicial roots
\begin{equation}
s=1,\qquad s=-\frac\sigma2 \, .
\end{equation}
These turn out to be independent of $F$, which is Eq.~\eqref{frobenius_3}, and holds below without a separate derivation for each case.

Next, we show in detail how these two consequences manifest themselves for different cases. In other words, we explain that the uncharged Vaidya, RNV, and Husain cases are three choices of $h$ realizing Eqs.~\eqref{eq:general} and Eq.~\eqref {eq:s2}. Thus we specialize $h$ to each of the three cases in turn, and in each substitute it into Eq.~\eqref{eq:general} and Eq.~\eqref{eq:s2}.

For the uncharged case, i.e., Schwarzschild Vaidya, discussed in \cite{Hiscock:1982pa}, we have $f=1-2\mu v/r$, $F=1-2/z-2\mu z$ and
$h=2\mu z^2-z+2$. We substitute them into Eq.~\eqref{eq:general} and see that $\sigma+2-h+zh'=\sigma+2\mu z^2$ reduces it to the $q_1\to0$ limit of Eq.~\eqref{Q_equation}. The same substituition, when applied to Eq.~\eqref{eq:s2}, gives us $h'=4\mu z-1$ reduced to
$\overline\kappa_1(z_3)=\mu z_3^2-z_3+3$ at the Cauchy horizon, which is the surface gravity in \cite{Hiscock:1982pa}.

For the RNV case, we note that $h=-q_1^2z^3+2\mu z^2-z+2$ as in Eq.~\eqref{h_equation}. Substituting it into Eq.~\eqref{eq:general}, using $\sigma+2-h+zh'=2\mu z^2-2q_1^2z^3$, reduces it to Eq.~\eqref{Q_equation}. Also, substituted into Eq.~\eqref{eq:s2}, using $\overline\kappa_1(z_3)=\tfrac12(3q_1^2z_3^3-4\mu z_3^2+z_3)$, makes it reduced to $\mu z_3^2-z_3+3$ once $q_1^2z_3^3$ is eliminated with $P(z_3)=0$, i.e., Eq.~\eqref{root_condition_z3}, Eq.~\eqref{s2_for_RNV}.

Finally, for the Husain class, we use $\alpha(v)=\alpha_1v$ to get  $h=-\alpha_1^{2n}z^{2n+1}+2\mu z^2-z+2$, as in Eq.~\eqref{rel_h_F}. From (\ref{eq:kappa1_general_h_root}),
\begin{equation}
\overline\kappa_1=\tfrac12\big[(2n{+}1)\alpha_1^{2n}z^{2n+1}-4\mu z^2+z\big],
\end{equation}
and on a root of Eq.~\eqref{HV_z_eqn}, where $\alpha_1^{2n}z^{2n+1}=2\mu z^2-z+2$,
\begin{equation}
\overline\kappa_1(z_{2n+1})=(2n{-}1)\mu z_{2n+1}^2-nz_{2n+1}+(2n{+}1),
\label{eq:husain-exact}
\end{equation}
which is Eq.~\eqref{Husain_kappa} exactly, for every $n \ge 1$ and every $\alpha_1$. Also, Eqs.~\eqref{eqchi} and \eqref{eq_T_Husain} remain unchanged once $\tilde\kappa_1$ is replaced by Eq.~\eqref{eq:husain-exact}, since the $v=v_0$ matching and the $z=0$ data never depended on which $h$ produced the root.

Let us emphasize that in Eqs.~\eqref{eq:general}--\eqref{eq:s2} we never used any data specific to RNV or Husain, except for the fact that $F(z)$ is self-similar and $h$ has a simple zero. Hence, the same equation, with the same exponent formula, governs \emph{every} self-similar Vaidya-type collapse described by the ansatz Eq.~\eqref{VaidyaMetric} irrespective of the profile $f$, and only the algebraic form of $h(z)$ changes from case to case. However, it should be noted that we are not claiming that our analysis covers self-similar collapse of a metric form different than Eq.~\eqref{VaidyaMetric} and Eq.~\eqref{eq:gen-metric}.

\subsection{The wave-equation exponent equals the classical-flux surface gravity} \label{subsec_flux}
The exponent $\overline\kappa_1(z_i)$ obtained above is derived using the wave equation, and it is the Frobenius indicial root of Eq.~\eqref{eq:general} at a homothetic horizon, fixed by $h(z)$ alone. We have not used any reference to Einstein's equation or to the matter content producing that $h(z)$. In the following we show that, independently and solely from Einstein's equation, the surface gravity fixed by the classical energy flux of the infalling null fluid agrees identically with the $\overline\kappa_1(z_i)$ obtained using the wave equation. Additionally, we show that this agreement is not case-by-case for RNV and for the Husain class, but for any self-similar $h(z)$. In our opinion, this agreement is novel and worth highlighting, since a quantity obtained by solving a wave equation on a fixed background agrees, term for term, with a quantity derived from the classical stress tensor alone for the entire class of self-similar Vaidya-type collapses.

Using $h=-zF$, $h'=-F-zF'$ in the expression of $\overline\kappa_1(z)$, we obtain
\begin{equation} \label{tildekappa_secV}
\overline\kappa_1(z)=\tfrac12zF(z)+\tfrac12z^2F'(z) .
\end{equation}
For the metric ansatz in Eq.~\eqref{VaidyaMetric}, with
arbitrary $f(v,r)$, the Einstein tensor can be computed, and one particular component becomes  $$G^r{}_v=-\tfrac1r\partial_vf .$$
Writing the infalling fluid's stress tensor as $T_{ab}=\mu_{\rm
flux}\,n_an_b$ with $n_a=\delta^v_a$ gives
\begin{equation}
    T^{\text{matter}}_{vv} = T^r{}_v=\mu_{\rm flux} \, .
\end{equation}
A radial Maxwell field does not contribute to this component, so Einstein's equation fixes $\mu_{\rm flux}$ independently of charge,
\begin{equation}
8\pi\mu_{\rm flux}=-\frac1r\partial_vf .
\end{equation}
Restricting to self-similar situations, which we are considering in this paper, we get $f=f(z)$, and hence $\partial_vf=f'(z)/r$ (from Eq.~\eqref{zeta_z_coord_trans}), finally leading us to $$4\pi
r^2\mu_{\rm flux}=-\tfrac12f'(z) \, .$$
Moreover, using $F=f-2/z$, and $F'=f'+2/z^2$, this
gives
\begin{equation}
\tfrac12z^2F'(z)=1+\tfrac12z^2f'(z)=1-4\pi v^2\mu_{\rm flux}(z) \, ,
\end{equation}
for every $z$, in particular on every homothetic horizon. On any zero $z_i$ of $F$ (hence of $h$, see Eq.~\eqref{rel_h_F}), the first term on the RHS of Eq.~\eqref{tildekappa_secV} vanishes and we get
\begin{equation}
\overline\kappa_1(z_i)=\tfrac12z_i^2F'(z_i)=1-4\pi
v_i^2\mu_{\rm flux}(z_i) .
\label{eq:kappa-is-k}
\end{equation}
From Eq.~\eqref{eq:kappa-is-k} it is evident why the wave-equation and Einstein-equation computations of the Cauchy-horizon temperature agree. Most importantly, this agreement will work for RNV, for the
whole Husain class, and for any other $h(z)$. Therefore, we learn that the surface gravity at any other simple root of $h$, such as $z_1$ and $z_2$ as in Eq.~\eqref{eq:roots} for the RNV case, needs no separate calculation, and the formula in Eq.~\eqref{eq:s2} gives us the desired expression for all the cases discussed in this paper.

In summary, in this section we have shown that for any self-similar Vaidya-type collapse, the mode equation, its exponent at every homothetic horizon, and its exponent at $z=0$ are determined entirely by a single function $h(z)$, independent of charge or any other feature of a specific profile. The horizon exponent $\overline\kappa_1(z_i)$, obtained from the wave equation alone, matches the surface gravity $1-4\pi v_i^2\mu_{\rm flux}(z_i)$, obtained independently from the classical energy flux of the infalling fluid. Schwarzschild Vaidya, RNV, and the Husain class are three choices of $h(z)$ for which this holds.

In \cite{Ghoshal:2026pdn}, an accretion-flux temperature 
\begin{equation}
T_{\rm eff}=\frac{4\mathcal{L}_{\xi}E(v,r)}{\mathcal{L}_{\xi}A},
\end{equation}
was proposed,  where $E(v,r)$ is the Misner--Sharp--Hernandez (MSH) quasi-local energy, which for the RNV solution is
\[
 E(v,r)=m(v)-\frac{q(v)^2}{2r}.
\] We may ask if it has any relation to the temperature found in this article. Let us first evaluate the $T_{\rm eff}$ in $z$ variable:
\begin{align}
 T_{\rm eff}(z)
 &=\frac{4E}{\mathcal{L}_{\xi}A}
 =\frac{4E}{8\pi r^2}
 =\frac{E}{2\pi r^2}\nonumber\\
 &=\frac{z^2\left(\mu-\frac12q_1^2z\right)}{2\pi v}
 =\frac{z^2(2\mu-q_1^2z)}{4\pi v}.
\end{align}
If we assign a notion of temperature to $\kappa_1(z_3),$ the surface-gravity temperature corresponding to HKH, from the  wave-equation exponent at a homothetic horizon \(z_3\), specialized to RNV, we get,
\begin{align}
 \widetilde{\kappa}_1(z_3)=\mu z_3^2-z_3+3.
\end{align}
It needs to be noted that one needs to scale it properly by $1/v$ for dimensional reasons. So the surface-gravity temperature at HKH is 
\begin{align}
    T_{sgz_3}=\frac{\mu z_3^2-z_3+3}{2\pi v}.
\end{align}
It is intriguing that an identity can be established using these two temperatures 
\begin{equation}
 4\pi v\left[T_{\rm eff}(z_3)+T_{sgz_3}(z_3)\right]
 =2+q_1^2z_3^3,
 \label{eq:sumrule}
\end{equation}
exactly for every $(\mu,q_1)$ in the physical domain. Equivalently,
\begin{equation}
 T_{\rm eff}(z_3)+T_{sgz_3 }(z_3)
 =T_{\rm stat}+\frac{q_1^2z_3^3}{4\pi v},
 \qquad T_{\rm stat}\equiv\frac{1}{2\pi v},
 \label{eq:sumrule2}
\end{equation}
where \(T_{\rm stat}\) is the common value both temperatures' sum takes when \(q_1=0\). The one extra term with charge traces entirely to the electromagnetic self-energy subtraction used in the quasi-local energy proposed in \cite{Ghoshal:2026pdn}. Therefore, $T_{\rm eff}$ is, up to that self-energy term, minus the deviation of the true temperature from its static value. $T_{\rm eff}$ therefore may correctly be related to a non-equilibrium temperature $T_F=\frac{\dot{E}}{\dot{S}}$, as indicated in \cite{Ghoshal:2026pdn}.

\section{Conclusion} \label{sec:conclude}

In this work, particle creation by a massless scalar field has been studied in a self-similar Reissner–Nordström–Vaidya spacetime. The analysis extends the calculation of Hiscock, Williams and Eardley \cite{Hiscock:1982pa} to electrically charged gravitational collapse. The existence of a homothetic Killing vector allows the scalar wave equation to be separated in the dynamical region. By matching solutions across different regions of spacetime, the Bogoliubov coefficients and the spectrum of the created particles have been obtained.

The particle spectrum is found to be quasithermal. Two effects contribute to its modification from the usual Hawking spectrum. The first arises from the propagation of scalar modes through the self-similar collapsing geometry. The second is associated with scattering of these modes by the singular region. When the latter contribution is neglected, the spectrum becomes thermal, with a modified temperature given by
\begin{equation*}
    T=\frac{\kappa_+}{2\pi} \left(\mu z_3^2-z_3+3\right)^{-1}
    = \frac{\kappa_+}{2 \pi}~|\overline{\kappa}_1^{-1}|,
\end{equation*}
where $\kappa_+$ is the surface gravity of the final Reissner–Nordström black hole at $r_+$ and $z_3 $ denotes the homothetic Killing horizon associated with the Cauchy horizon, where the conformally invariant geometric surface gravity $\overline{\kappa}_1$ of the collapsed RNV spacetime has been computed. The temperature therefore depends on the geometry of the collapsing region, as well as on the parameters of the final black hole. In particular, the electric charge affects the temperature through both the final black-hole surface gravity and the location of the homothetic Killing horizon.

An interesting result is the relation between the modified temperature and the conformally invariant geometric surface gravity of the homothetic Killing horizon. The ratio of the modified temperature to the ordinary Hawking temperature is determined by the inverse magnitude of this geometric surface gravity. This provides a connection between the geometrical properties of the dynamical horizon and the particle spectrum measured at future null infinity. In the uncharged limit, the corresponding result of \cite{Hiscock:1980ze} is recovered.

The analysis has also been extended to a broader class of self-similar Husain–Vaidya spacetimes. The same general structure of the particle spectrum is obtained, with the temperature modified according to the corresponding homothetic Killing horizon. 

Furthermore, we also show that this structure is not special to RNV or Husain--Vaidya. It holds for any spherically symmetric self-similar Vaidya-type collapse, for an arbitrary profile function $h(z)$. At every homothetic horizon, the wave-equation exponent governing the particle spectrum is identically the conformally invariant surface gravity associated with that horizon, irrespective of the specific profile. This profile-independent universality is itself one of the central results of this paper. We further show that this same surface gravity, and hence the relation between the modified temperature and the Hawking temperature, is determined by the sign of the classical energy flux of the infalling null fluid across the horizon. More specifically, the emitted radiation is hotter than that of the final black hole precisely when this flux is positive.

In summary, the broad and principal physical result is that the radiation emitted by the final black hole can carry information about its formation. Even when the singularity-induced scattering is neglected, the temperature is not determined solely by the surface gravity of the final stationary geometry. The self-similar collapse produces an additional modification, while scattering introduces further frequency dependence. These results demonstrate the importance of the dynamical geometry in determining the spectrum of particles created during gravitational collapse. 

Although our analyses of particle creation in RNV-type black holes offer many insights for such self-similar Vaidya-like spacetimes, generalizing this for rotating Vaidya-like metrics \cite{PhysRevD.102.124032} will be an interesting study that may give us insights into models that are more astrophysically viable. We wish to report on this aspect in the future. On the other hand the studies carried out here may be useful to investigate ringdown properties for dynamical black holes \cite{Redondo-Yuste:2023ipg, Capuano:2026tjy}.

\textbf{Acknowledgements:}
ChatGPT (OpenAI) was used to perform various consistency checks, and also to copy-edit and organize the manuscript. The authors take full responsibility for the contents. SB extends thanks to the organizers of the conference Concepts of Quantum and Spacetime, March 9-12, 2026, at KEK, Tsukuba, Japan, where part of this work was presented. RG gratefully acknowledges the organizers of the conference “Cosmo Gravitas II,” held in Pattaya, Thailand, from November 16 to 20, 2026, for the invitation, where part of this work was presented. RG also sincerely acknowledges IIT Kanpur for the full financial support for travel expenses.

\appendix

\section{Frobenius analysis for RNV } \label{app:Frobenius_RNV}

Here we provide the detailed calculations to obtain the Frobenius series solutions of $Q(z)$, used for the near-horizon analysis of RNV spacetime described in \ref{sec:Hawking_rad}. Consider the differential equation

\begin{equation} \label{Q_equation_A1}
a(z)\,Q''(z)+b(z)\,Q'(z)+c(z)\,Q(z)=0,
\end{equation}
where
\begin{align} \label{eq_A2}
a(z) &= z\left(2-z-q_1^2 z^3+2\mu z^2\right),\\ \label{A3}
b(z) &= -2q_1^2 z^3+2\mu z^2+\sigma,\\ \label{A4}
c(z) &= l(l+1)-\frac{\sigma}{z}.
\end{align}

\textbf{I. near $z=z_3$ :} \\

We assume that $z=z_3$ is the smallest root of
\begin{equation}
q_1^2 z_3^3-2\mu z_3^2+z_3-2=0.
\label{rootcondition}
\end{equation}

Since
\begin{equation}
a(z_3)=0,
\end{equation}
the point $z=z_3$ is a regular singular point provided that
$a'(z_3)\neq 0$, i.e. $z_3$ is a simple root.

We therefore seek a Frobenius solution of the form
\begin{equation}
Q(z)= (z-z_3)^s
\sum_{n=0}^{\infty} a_n (z-z_3)^n,
\qquad a_0\neq 0.
\end{equation}  

To determine the indicial equation, it is sufficient to retain the
leading behaviour
\begin{equation}
Q(z)\sim (z-z_3)^s.
\end{equation}
Then
\begin{align}
Q'(z) &\sim s(z-z_3)^{s-1},\\
Q''(z) &\sim s(s-1)(z-z_3)^{s-2}.
\end{align}
Expanding the coefficient functions about $z=z_3$,
\begin{align}
a(z) &= a'(z_3)(z-z_3)+\cdots,\\
b(z) &= b(z_3)+\cdots.
\end{align}
Substituting into the differential equation and collecting the lowest
power $(z-z_3)^{s-1}$ yields
\begin{equation}
s\Big[(s-1)a'(z_3)+b(z_3)\Big]=0.
\end{equation}
Hence the indicial roots are
\begin{equation}
s_1=0,
\qquad
s_2=1-\frac{b(z_3)}{a'(z_3)}.
\label{indicialgeneral}
\end{equation}
The required quantities are
\begin{align}
a'(z_3)
&=
z_3\left(-1-3q_1^2z_3^2+4\mu z_3\right),
\\
b(z_3)
&=
-2q_1^2z_3^3+2\mu z_3^2+\sigma.
\end{align}
Therefore
\begin{equation}
{
s_1=0,
}
\end{equation}
and
\begin{equation}
{
s_2=
1-
\frac{-2q_1^2z_3^3+2\mu z_3^2+\sigma}
     {z_3\left(-1-3q_1^2z_3^2+4\mu z_3\right)}.
}
\end{equation}
Using the root condition Eq.~\eqref{rootcondition},
\[
q_1^2 z_3^3=2\mu z_3^2-z_3+2,
\]
one finds
\begin{align}
b(z_3)
&=
-2(2\mu z_3^2-z_3+2)+2\mu z_3^2+\sigma
\nonumber\\
&=
-2\mu z_3^2+2z_3-4+\sigma,
\end{align}
and
\begin{align}
a'(z_3)
&=
z_3\left[
-1-3\left(\frac{2\mu z_3^2-z_3+2}{z_3}\right)
+4\mu z_3
\right]
\nonumber\\
&=
2\left(z_3-\mu z_3^2-3\right).
\end{align}
Substituting these expressions into Eq.~\eqref{indicialgeneral} gives
\begin{equation}
{
s_2=
\frac{\sigma+2}
     {2\left(\mu z_3^2-z_3+3\right)}.
}
\end{equation}

Hence the Frobenius exponents at the regular singular point $z=z_3$ are
\begin{equation}
{
s=0,
\qquad
s=
\frac{\sigma+2}
     {2\left(\mu z_3^2-z_3+3\right)}.
}
\end{equation}

\subsubsection*{\textbf{Special case: $q_1=0 :$ Schwarzschild Vaidya}}~~

For $q_1=0$, the horizon equation reduces to
\begin{equation}
1-\frac{2}{z_3}-2\mu z_3=0,
\end{equation}
or
\begin{equation}
2\mu z_3^2-z_3+2=0.
\label{q10root}
\end{equation}
The second Frobenius exponent becomes
\begin{equation}
s_2=
\frac{\sigma+2}
     {2\left(\mu z_3^2-z_3+3\right)}.
\end{equation}
Using Eq.~\eqref{q10root},
\begin{equation}
\mu z_3^2=\frac{z_3-2}{2},
\end{equation}
and therefore
\begin{align}
2\left(\mu z_3^2-z_3+3\right)
&=
2\left(\frac{z_3-2}{2}-z_3+3\right)
\nonumber\\
&=
4-z_3.
\end{align}
Thus
\begin{equation}
{
s_1=0,
\qquad
s_2=\frac{\sigma+2}{4-z_3}.
}
\end{equation}
The roots of Eq.~\eqref{q10root} are
\begin{equation}
z_3=
\frac{1\pm\sqrt{1-16\mu}}
     {4\mu},
\qquad (\mu\neq 0).
\end{equation}
Choosing the smaller root,
\begin{equation}
z_3=
\frac{1-\sqrt{1-16\mu}}
     {4\mu},
\end{equation}
gives
\begin{equation}
{
s_2=
\frac{4\mu(\sigma+2)}
     {16\mu-1+\sqrt{1-16\mu}}.
}
\end{equation}

\textbf{II. near $z=0$ :} \\
In this case, if we just replace the Frobenius solution
\begin{equation}
Q(z)\sim z^s
\end{equation}
in Eq. (\ref{Q_equation_A1}) along with the coefficients (\ref{eq_A2}) to (\ref{A4}),  up to leading-order consideration, the following is obtained,
\begin{equation}
  z^s  (s-1) (2 s+\sigma ) =0
\end{equation}
\begin{equation}
    \Rightarrow 
    { s_1=1, ~~~s_2=-\frac{\sigma}{2}}.
\end{equation}

\section{The bound $z_3<9/2$ for $\mu<2/27$}
\label{app:z3-bound}

In this appendix we explain in detail the bound $z_3<9/2$ used in section \ref{sec:Hawking_rad}; see the discussion around Eq.\eqref{rel_mu_q1_1}. Depending on $(\mu,q_1)$, the cubic Eq.~\eqref{eqz_cubic} has either one or three positive real roots. These two regimes are separated by the locus where the two roots coincide; moving across it, a pair of real roots either splits apart or merges, becoming complex. Therefore, to answer how large $z_3$ can be, we need to see where the merging locus lies and where the paper's physicality condition, i.e., Eq.\eqref{eq:phys}, sits with respect to it.

We first locate the merging locus itself. A double root at $z=d$ satisfies both $P(d)=0$ and $P'(d)=0$,  where $P(z)\equiv q_1^2z^3-2\mu z^2+z-2$, see Eq.~\eqref{eqz_cubic}. Eliminating $q_1^2$ between these two conditions gives a one-parameter curve,
\begin{equation}
\mu=\frac{d-3}{d^2},\qquad q_1^2=\frac{d-4}{d^3},\qquad d\ge4.
\label{eq:disc}
\end{equation}
At $d=4$ this is $(\mu,q_1)=(1/16,0)$, the familiar uncharged threshold \cite{Hiscock:1982pa}. Now, turning on charge moves the merging point to larger $d$.  For $4<d<6$, the pair that merges is $(z_2,z_3)$, i.e., the Cauchy horizon itself merging with the next root that is bigger than it. Hence, this branch controls how large $z_3$ can be. Note that for $d>6$ it is instead $z_1$ and $z_2$ that merge, which does not bound $z_3$ at all and is not relevant for our concern here.

Next, we ask where the physical condition Eq.\eqref{eq:phys} lies relative to this locus. On the curve \eqref{eq:disc}, $q_1=\mu$ translates into
\begin{equation}
\frac{d-4}{d^3}=\left(\frac{d-3}{d^2}\right)^{\!2}
\;\Longrightarrow\; d=\frac92 .
\end{equation}
In other words, the line $q_1=\mu$ first touches the merging locus \eqref{eq:disc} exactly at $d=9/2$, where $\mu=(d-3)/d^2=2/27$. Since $d=9/2$ lies in the range $4<d<6$ identified above, this is precisely the $z_2$--$z_3$ merging point, not the irrelevant $z_1$--$z_2$ one.

With this, we can justify the bound on $z_3$. For $\mu<2/27$ the line $q_1=\mu$ has not yet reached the merging locus, so it still lies entirely inside the three-real-root region, on the same side as the uncharged threshold $d=4$. As $\mu$ increases toward $2/27$ along the physicality line, the three roots simply close up on this branch, and $z_3$ climbs monotonically toward its limiting value $d=9/2$ without ever crossing it (crossing would require $q_1>\mu$, outside the physical domain). Hence
\begin{equation}
z_3<\frac92 \qquad\text{whenever}\qquad \mu<\frac2{27},
\end{equation}
and since $0<q_1<\mu$ forces $\mu<2/27$ in the first place, this bound holds throughout the entire physical domain of our analysis Eq.~\eqref{eq:phys}. Hence, we have explained that it is not an extra assumption, but a consequence of the one already stated.

\bibliographystyle{JHEP}
\bibliography{ref_Hawking_RNV.bib}

\providecommand{\href}[2]{#2}\begingroup\raggedright\begin{thebibliography}{10}

\bibitem{Birrell:1982ix}
N.D.~Birrell and P.C.W.~Davies, \emph{{Quantum Fields in Curved Space}},
  Cambridge Monographs on Mathematical Physics, Cambridge University Press,
  Cambridge, UK (1982),
  \href{https://doi.org/10.1017/CBO9780511622632}{10.1017/CBO9780511622632}.

\bibitem{Hawking:1975vcx}
S.W.~Hawking, \emph{{Particle Creation by Black Holes}},
  \href{https://doi.org/10.1007/BF02345020}{\emph{Commun. Math. Phys.}
  {\bfseries 43} (1975) 199}.

\bibitem{Wald:1975kc}
R.M.~Wald, \emph{{On Particle Creation by Black Holes}},
  \href{https://doi.org/10.1007/BF01609863}{\emph{Commun. Math. Phys.}
  {\bfseries 45} (1975) 9}.

\bibitem{Bardeen:1973gs}
J.M.~Bardeen, B.~Carter and S.W.~Hawking, \emph{{The Four laws of black hole
  mechanics}}, \href{https://doi.org/10.1007/BF01645742}{\emph{Commun. Math.
  Phys.} {\bfseries 31} (1973) 161}.

\bibitem{Bekenstein:1973ur}
J.D.~Bekenstein, \emph{{Black holes and entropy}},
  \href{https://doi.org/10.1103/PhysRevD.7.2333}{\emph{Phys. Rev. D} {\bfseries
  7} (1973) 2333}.

\bibitem{Parker:1968mv}
L.~Parker, \emph{{Particle creation in expanding universes}},
  \href{https://doi.org/10.1103/PhysRevLett.21.562}{\emph{Phys. Rev. Lett.}
  {\bfseries 21} (1968) 562}.

\bibitem{Parker:1971pt}
L.~Parker, \emph{{Quantized fields and particle creation in expanding
  universes. 2.}}, \href{https://doi.org/10.1103/PhysRevD.3.346}{\emph{Phys.
  Rev. D} {\bfseries 3} (1971) 346}.

\bibitem{Ford:2021syk}
L.H.~Ford, \emph{{Cosmological particle production: a review}},
  \href{https://doi.org/10.1088/1361-6633/ac1b23}{\emph{Rept. Prog. Phys.}
  {\bfseries 84} (2021) 116901}
  [\href{https://arxiv.org/abs/2112.02444}{{\ttfamily 2112.02444}}].

\bibitem{Penrose:1969pc}
R.~Penrose, \emph{{Gravitational collapse: The role of general relativity}},
  \href{https://doi.org/10.1023/A:1016578408204}{\emph{Riv. Nuovo Cim.}
  {\bfseries 1} (1969) 252}.

\bibitem{Wald:1997wa}
R.M.~Wald, \emph{{Gravitational collapse and cosmic censorship}},  pp.~69--85,
  10, 1997, \href{https://doi.org/10.1007/978-94-017-0934-7_5}{DOI}
  [\href{https://arxiv.org/abs/gr-qc/9710068}{{\ttfamily gr-qc/9710068}}].

\bibitem{Christodoulou:1984mz}
D.~Christodoulou, \emph{{Violation of cosmic censorship in the gravitational
  collapse of a dust cloud}},
  \href{https://doi.org/10.1007/BF01223743}{\emph{Commun. Math. Phys.}
  {\bfseries 93} (1984) 171}.

\bibitem{Joshi:1993zg}
P.S.~Joshi and I.H.~Dwivedi, \emph{{Naked singularities in spherically
  symmetric inhomogeneous Tolman-Bondi dust cloud collapse}},
  \href{https://doi.org/10.1103/PhysRevD.47.5357}{\emph{Phys. Rev. D}
  {\bfseries 47} (1993) 5357}
  [\href{https://arxiv.org/abs/gr-qc/9303037}{{\ttfamily gr-qc/9303037}}].

\bibitem{Christodoulou:1994hg}
D.~Christodoulou, \emph{{Examples of naked singularity formation in the
  gravitational collapse of a scalar field}},
  \href{https://doi.org/10.2307/2118619}{\emph{Annals Math.} {\bfseries 140}
  (1994) 607}.

\bibitem{Harada:2001nj}
T.~Harada, H.~Iguchi and K.-i.~Nakao, \emph{{Physical processes in naked
  singularity formation}},
  \href{https://doi.org/10.1143/PTP.107.449}{\emph{Prog. Theor. Phys.}
  {\bfseries 107} (2002) 449}
  [\href{https://arxiv.org/abs/gr-qc/0204008}{{\ttfamily gr-qc/0204008}}].

\bibitem{doi:10.1142/S0217751X18501026}
V.~Vertogradov, \emph{The eternal naked singularity formation in the case of
  gravitational collapse of generalized vaidya space–time},
  \href{https://doi.org/10.1142/S0217751X18501026}{\emph{International Journal
  of Modern Physics A} {\bfseries 33} (2018) 1850102}
  [\href{https://arxiv.org/abs/https://doi.org/10.1142/S0217751X18501026}{{\ttfamily
  https://doi.org/10.1142/S0217751X18501026}}].

\bibitem{Hiscock:1982pa}
W.A.~Hiscock, L.G.~Williams and D.M.~Eardley, \emph{{Creation of particles by
  shell-focusing singularities}},
  \href{https://doi.org/10.1103/PhysRevD.26.751}{\emph{Phys. Rev. D} {\bfseries
  26} (1982) 751}.

\bibitem{Eardley:1978tr}
D.M.~Eardley and L.~Smarr, \emph{{Time function in numerical relativity.
  Marginally bound dust collapse}},
  \href{https://doi.org/10.1103/PhysRevD.19.2239}{\emph{Phys. Rev. D}
  {\bfseries 19} (1979) 2239}.

\bibitem{PhysRevD.17.1485}
L.H.~Ford and L.~Parker, \emph{Creation of particles by singularities in
  asymptotically flat spacetimes},
  \href{https://doi.org/10.1103/PhysRevD.17.1485}{\emph{Phys. Rev. D}
  {\bfseries 17} (1978) 1485}.

\bibitem{Ghoshal:2026pdn}
R.~Ghoshal, N.~Kundu and S.~Bhattacharjee, \emph{{Homothetic Killing horizons
  in generic Vaidya spacetimes}},
  \href{https://doi.org/10.1103/453t-xfmr}{\emph{Phys. Rev. D} {\bfseries 114}
  (2026) 024051} [\href{https://arxiv.org/abs/2604.09760}{{\ttfamily
  2604.09760}}].

\bibitem{Waugh:1986jh}
B.~Waugh and K.~Lake, \emph{{Double Null Coordinates for the Vaidya Metric}},
  \href{https://doi.org/10.1103/PhysRevD.34.2978}{\emph{Phys. Rev. D}
  {\bfseries 34} (1986) 2978}.

\bibitem{Lake:1991bff}
K.~Lake and T.~Zannias, \emph{{Structure of singularities in the spherical
  gravitational collapse of a charged null fluid}},
  \href{https://doi.org/10.1103/PhysRevD.43.1798}{\emph{Phys. Rev. D}
  {\bfseries 43} (1991) 1798}.

\bibitem{Koh:2020hta}
S.~Koh, M.~Park and A.M.~Sherif, \emph{{Thermodynamics with conformal Killing
  vector in the charged Vaidya metric}},
  \href{https://doi.org/10.1007/JHEP02(2024)028}{\emph{JHEP} {\bfseries 24}
  (2020) 028} [\href{https://arxiv.org/abs/2309.17398}{{\ttfamily
  2309.17398}}].

\bibitem{Ojako:2019gwc}
S.~Ojako, R.~Goswami, S.D.~Maharaj and R.~Narain, \emph{{Conformal symmetries
  in generalised Vaidya spacetimes}},
  \href{https://doi.org/10.1088/1361-6382/ab5e2d}{\emph{Class. Quant. Grav.}
  {\bfseries 37} (2020) 055005}
  [\href{https://arxiv.org/abs/1904.08120}{{\ttfamily 1904.08120}}].

\bibitem{Hiscock:1980ze}
W.A.~Hiscock, \emph{{Models of Evaporating Black Holes}},
  \href{https://doi.org/10.1103/PhysRevD.23.2813}{\emph{Phys. Rev. D}
  {\bfseries 23} (1981) 2813}.

\bibitem{Miyamoto:2010vn}
U.~Miyamoto, H.~Nemoto and M.~Shimano, \emph{{Particle Creation by Naked
  Singularities in Higher Dimensions}},
  \href{https://doi.org/10.1103/PhysRevD.83.084054}{\emph{Phys. Rev. D}
  {\bfseries 83} (2011) 084054}
  [\href{https://arxiv.org/abs/1012.2374}{{\ttfamily 1012.2374}}].

\bibitem{Capuano:2024qhv}
L.~Capuano, L.~Santoni and E.~Barausse, \emph{{Perturbations of the Vaidya
  metric in the frequency domain: Quasinormal modes and tidal response}},
  \href{https://doi.org/10.1103/PhysRevD.110.084081}{\emph{Phys. Rev. D}
  {\bfseries 110} (2024) 084081}
  [\href{https://arxiv.org/abs/2407.06009}{{\ttfamily 2407.06009}}].

\bibitem{Bini:2026wdt}
D.~Bini and G.~Esposito, \emph{{Bekenstein-Hawking temperature from the
  Schwarzian}},  \href{https://arxiv.org/abs/2606.00911}{{\ttfamily
  2606.00911}}.

\bibitem{Guo:2026qoq}
X.-K.~Guo and X.~Pang, \emph{{Double null coordinates for Kerr-Vaidya
  spacetime}},  \href{https://arxiv.org/abs/2611.16141}{{\ttfamily
  2611.16141}}.

\bibitem{Husain:1995bf}
V.~Husain, \emph{{Exact solutions for null fluid collapse}},
  \href{https://doi.org/10.1103/PhysRevD.53.R1759}{\emph{Phys. Rev. D}
  {\bfseries 53} (1996) 1759}
  [\href{https://arxiv.org/abs/gr-qc/9511011}{{\ttfamily gr-qc/9511011}}].

\bibitem{Hayward:1993wb}
S.A.~Hayward, \emph{{General laws of black hole dynamics}},
  \href{https://doi.org/10.1103/PhysRevD.49.6467}{\emph{Phys. Rev. D}
  {\bfseries 49} (1994) 6467}.

\bibitem{Nielsen:2007ac}
A.B.~Nielsen and J.H.~Yoon, \emph{{Dynamical surface gravity}},
  \href{https://doi.org/10.1088/0264-9381/25/8/085010}{\emph{Class. Quant.
  Grav.} {\bfseries 25} (2008) 085010}
  [\href{https://arxiv.org/abs/0711.1445}{{\ttfamily 0711.1445}}].

\bibitem{Cropp:2013zxi}
B.~Cropp, S.~Liberati and M.~Visser, \emph{{Surface gravities for non-Killing
  horizons}},
  \href{https://doi.org/10.1088/0264-9381/30/12/125001}{\emph{Class. Quant.
  Grav.} {\bfseries 30} (2013) 125001}
  [\href{https://arxiv.org/abs/1302.2383}{{\ttfamily 1302.2383}}].

\bibitem{Hammad:2018ddv}
F.~Hammad, {\'E}.~Mass{\'e} and P.~Labelle, \emph{{Black hole mechanics and
  thermodynamics in the light of Weyl transformations}},
  \href{https://doi.org/10.1103/PhysRevD.98.104049}{\emph{Phys. Rev. D}
  {\bfseries 98} (2018) 104049}
  [\href{https://arxiv.org/abs/1811.12201}{{\ttfamily 1811.12201}}].

\bibitem{Jacobson:1993pf}
T.~Jacobson and G.~Kang, \emph{{Conformal invariance of black hole
  temperature}},
  \href{https://doi.org/10.1088/0264-9381/10/11/002}{\emph{Class. Quant. Grav.}
  {\bfseries 10} (1993) L201}
  [\href{https://arxiv.org/abs/gr-qc/9307002}{{\ttfamily gr-qc/9307002}}].

\bibitem{Nielsen:2017hxt}
A.B.~Nielsen and A.A.~Shoom, \emph{{Conformal Killing horizons and their
  thermodynamics}},
  \href{https://doi.org/10.1088/1361-6382/aab505}{\emph{Class. Quant. Grav.}
  {\bfseries 35} (2018) 105008}
  [\href{https://arxiv.org/abs/1708.08015}{{\ttfamily 1708.08015}}].

\bibitem{Bonnor:1970zz}
W.B.~Bonnor and P.C.~Vaidya, \emph{{Spherically symmetric radiation of charge
  in Einstein-Maxwell theory}},
  \href{https://doi.org/10.1007/BF00756891}{\emph{Gen. Rel. Grav.} {\bfseries
  1} (1970) 127}.

\bibitem{sultana2004conformal}
J.~Sultana and C.~Dyer, \emph{Conformal killing horizons},
  \href{https://doi.org/https://doi.org/10.1063/1.1814417}{\emph{Journal of
  Mathematical Physics} {\bfseries 45} (2004) 4764}.

\bibitem{nielsen2014revisiting}
A.B.~Nielsen, \emph{Revisiting vaidya horizons},
  \href{https://doi.org/https://doi.org/10.3390/galaxies2010062}{\emph{Galaxies}
  {\bfseries 2} (2014) 62}.

\bibitem{Tarafdar:2022rzz}
A.~Tarafdar and S.~Bhattacharjee, \emph{{Slowly evolving horizons in Einstein
  gravity and beyond}},
  \href{https://doi.org/10.1088/1361-6382/acf434}{\emph{Class. Quant. Grav.}
  {\bfseries 40} (2023) 205017}
  [\href{https://arxiv.org/abs/2210.15246}{{\ttfamily 2210.15246}}].

\bibitem{PhysRevD.95.124033}
B.~Creelman and I.~Booth, \emph{Collapse and bounce of null fluids},
  \href{https://doi.org/10.1103/PhysRevD.95.124033}{\emph{Phys. Rev. D}
  {\bfseries 95} (2017) 124033}.

\bibitem{PhysRevD.102.124032}
P.K.~Dahal and D.R.~Terno, \emph{Kerr--vaidya black holes},
  \href{https://doi.org/10.1103/PhysRevD.102.124032}{\emph{Phys. Rev. D}
  {\bfseries 102} (2020) 124032}.

\bibitem{Redondo-Yuste:2023ipg}
J.~Redondo-Yuste, D.~Pere{\~n}iguez and V.~Cardoso, \emph{{Ringdown of a
  dynamical spacetime}},
  \href{https://doi.org/10.1103/PhysRevD.109.044048}{\emph{Phys. Rev. D}
  {\bfseries 109} (2024) 044048}
  [\href{https://arxiv.org/abs/2312.04633}{{\ttfamily 2312.04633}}].

\bibitem{Capuano:2026tjy}
L.~Capuano, T.~Lovo, G.~Prieto-Varela, S.~Sarkar, A.~Kuntz, E.~Barausse et~al.,
  \emph{{When the Ringing Stops: Purely Imaginary Modes in the Ringdown
  Spectrum of Dynamical Black Holes}},
  \href{https://arxiv.org/abs/2605.28951}{{\ttfamily 2605.28951}}.

\end{thebibliography}\endgroup

\end{document}